\pdfoutput=1
\documentclass[journal, 10pt]{IEEEtran}
\usepackage[colorlinks,
            linkcolor=blue,
            anchorcolor=red,
            citecolor=blue]{hyperref}

\usepackage{booktabs}

\usepackage{diagbox} %
\usepackage{graphicx}

\usepackage{psfrag}
\usepackage{subfigure}
\usepackage{url}
\usepackage{stfloats}
\usepackage{amsfonts,amssymb,amsmath,bm,paralist,theorem,cite,ifthen,color,nccmath}
\usepackage[font=small]{caption}
\usepackage{calc}
\usepackage{enumerate}
\usepackage{multirow}
\usepackage{makecell}
\usepackage[linesnumbered,ruled]{algorithm2e}
\usepackage{setspace}
\usepackage{array}
\usepackage{float}
\usepackage{soul}
\usepackage{titlesec}

\newcommand\eh{{\mathbf h}}

\newcommand\eH{{\mathbf H}}

\newcommand\bmth{{\bm\theta}}
\newcommand\bmph{{\bm\phi}}

\graphicspath{{Figures/}}

\newcommand\Nt{\ensuremath{ N_{\rm t} }}
\newcommand\Nr{\ensuremath{ N_{\rm r} }}
\newcommand\Nrf{\ensuremath{ N_{\rm RF} }}

\newcommand\ssb{\ensuremath{ \mathbf{s} }}
\newcommand\Cs{\ensuremath{{\mathbb{C}}}}

\newcommand\rmc{\ensuremath{ \mathrm{c} }}
\newcommand\rms{\ensuremath{ \mathrm{s} }}

\newcommand\rmf{\ensuremath{ \mathrm{F} }}

\newcommand\Wset{\ensuremath{\mathcal W}}          %
\newcommand\Sset{\ensuremath{\mathcal S_0}}        %

\def\BibTeX{{\rm B\kern-.05em{\sc i\kern-.025em b}\kern-.08em
T\kern-.1667em\lower.7ex\hbox{E}\kern-.125emX}}

\newtheorem{lemma}{Lemma}
\newtheorem{theorem}{Theorem}
\newtheorem{proposition}{Proposition}

\SetKwInput{Input}{input}
\SetKwInput{Output}{output}

\usepackage{array}
\newcolumntype{L}[1]{>{\raggedright\let\newline\\\arraybackslash\hspace{0pt}}m{#1}}
\newcolumntype{C}[1]{>{\centering\let\newline\\\arraybackslash\hspace{0pt}}m{#1}}
\newcolumntype{R}[1]{>{\raggedleft\let\newline\\\arraybackslash\hspace{0pt}}m{#1}}

\newtheorem{remark}{Remark}

\IEEEoverridecommandlockouts
\def\specialpapernotice#1{\if@confmode%
	\def\@specialpapernotice{{\sublargesize\textit{#1}\vspace*{1em}}}%
	\else%
	\def\@specialpapernotice{{\\*[1.5ex]\sublargesize\textit{#1}}\vspace*{-2ex}}%
	\fi}

\makeatletter\patchcmd{\@makecaption}{\scshape}{}{}{}

\usepackage[all=normal,paragraphs=tight,floats=normal,mathspacing=normal,wordspacing=tight,charwidths=tight,mathdisplays=normal,leading=normal]{savetrees}

\newcommand{\T}{{\scriptscriptstyle\mathsf{T}}}
\renewcommand{\H}{{\scriptscriptstyle\mathsf{H}}}

\allowdisplaybreaks
\begin{document}
\setlength{\abovedisplayskip}{3.5pt}
\setlength{\belowdisplayskip}{3.5pt}

\titlespacing{\section}{-0.64 cm}{4pt}{2pt}
\titlespacing{\subsection}{0 cm}{4pt}{2pt}

\title{Linear-Complexity Hybrid Beamforming for ISAC: From Optimization to Deep Unfolding}
\author{Tianyu Fang, \IEEEmembership{Student Member, IEEE}, Nhan Thanh Nguyen, \IEEEmembership{Senior Member, IEEE}, and Markku Juntti, \IEEEmembership{Fellow, IEEE}
\vspace{-0.8cm}
\thanks{

\par T. Fang, N. T. Nguyen, and M. Juntti are with the Centre for Wireless Communications, University of Oulu, 90014 Oulu, Finland (e-mail:
\{tianyu.fang, markku.juntti, nhan.nguyen\}@oulu.fi).}}

\maketitle

\begin{abstract}
This paper investigates hybrid beamforming (HBF) for integrated sensing and communications (ISAC), focusing on the tradeoff between the multiuser communications sum rate (SR) and the multi-target sensing Cramér–Rao lower bound (CRLB). The resulting optimization is challenging because of the nonconvex SR and CRLB expressions, hardware-constrained analog–digital architecture, and high computational cost for large arrays. We establish the full-power property of locally optimal solutions and reveal a compact computational structure, deriving matrix-chain representations that evaluate the sensing Fisher information matrix and the SR–CRLB gradient without constructing high-dimensional matrices. Based on these results, we propose a shifted successive projection HBF (SSP-HBF) algorithm that constructs a shifted beamformer and projects it onto the hardware-feasible HBF set. For fixed numbers of users, targets, and RF chains, its dominant complexity scales linearly with the number of transmit antennas. We further develop Deep-SSP-HBF by unfolding SSP-HBF and learning a few bounded layer-wise parameters. Numerical results show that Deep-SSP-HBF achieves nearly $99\%$ of the long-run SSP-HBF objective improvement with $90.8\%$ fewer iterations and up to $43\times$ lower runtime, while generalizing well across diverse system configurations.

\end{abstract}


\section{Introduction}\label{Sec:intro}

Integrated sensing and communications (ISAC) has emerged as a key enabling
technology for future wireless networks by allowing communications and
sensing functionalities to share spectrum, hardware, and signal-processing
resources~\cite{prelcic2024overview,zhang2026overview}. In particular,
large-scale antenna arrays provide abundant spatial degrees of freedom for
simultaneously serving multiple communications users and sensing surrounding
targets~\cite{lu2024XLMIMOISAC}. However, implementing a fully digital
beamforming architecture for such large arrays requires one radio-frequency
(RF) chain per antenna, resulting in considerable hardware cost and power
consumption~\cite{jiang2024THz}. Hybrid beamforming (HBF), which realizes
the transmit beamformer through a digital beamformer with a reduced number
of RF chains followed by an analog phase-shifter network, provides a
hardware-efficient alternative~\cite{Molisch2017}. Nevertheless, the
reduced number of RF chains and the hardware constraints imposed by the
analog beamforming network introduce additional restrictions on the
achievable transmit beamformer, making communications--sensing beamforming
design considerably more challenging~\cite{Zhou2022ISACWaveformSurvey}. 

\subsection{Related Works}
Beamforming design for ISAC has been widely studied under fully digital architectures. Early works balanced multi-user communications against sensing criteria such as beampattern matching and sensing power~\cite{Liu2020JointTransmitBF,Liu2018MUMIMORadar}, while subsequent studies adopted the Cram\'er--Rao lower bound (CRLB) as a sensing metric under communications constraints~\cite{Liu2022CRBOptimization,Tang2025DualFunctionMultiTarget}. The direct sum-rate (SR)--CRLB tradeoff has also been investigated under fully digital beamforming. Zhu \emph{et al.} proposed a semidefinite relaxation (SDR)-based method with favorable performance and a lower-complexity alternative with reduced computational cost at the expense of some performance loss~\cite{Zhu2023InformationSensingBF}, whereas Wu \emph{et al.} characterized the globally optimal tradeoff using branch-and-bound~\cite{Wu2024GlobalISACBF}. In our previous works, we developed low-complexity algorithms that achieve performance comparable to the SDR-based approach while further revealing that stationary fully digital beamformers lie in a low-dimensional subspace determined by the communications channels and sensing steering vectors and their derivatives~\cite{Fang2025LowComplexityCRLBSR,Fang2026OptimalISAC}. However, this low-dimensional characterization generally does not carry over to HBF because the effective beamformer must be factorized into analog and digital components, with the analog component satisfying hardware-imposed constraints.

Motivated by the prohibitive RF-chain and hardware cost of fully digital
large-scale arrays, HBF has been extensively studied in communications
systems and has recently attracted considerable attention in ISAC. Existing HBF designs generally follow two routes, namely two-stage designs
that first obtain a fully digital beamformer and then approximate it by
an HBF decomposition~\cite{Yu2016AltMinHBF,Qi2022HybridISAC, nguyen2023multiuser}, and direct
designs that optimize the objective under the HBF hardware constraints. The
former are simple but do not solve the original HBF problem, whereas the
latter generally achieve better performance at a higher computational cost. Early
HBF designs exploited sub-arrayed architectures for joint sensing and
communications~\cite{Liu2019SubarrayedISACHBF}, while subsequent works considered communications quality-of-service (QoS)-aware beampattern design~\cite{Cheng2022QoSAwareHBF}. More recently, the CRLB has been directly
incorporated into HBF design. For example, partially connected HBF was
designed to minimize the CRLB of target-angle estimation subject to
communications signal-to-interference-plus-noise ratio (SINR) requirements~\cite{Wang2022PartiallyConnectedISAC},
while recent studies have investigated CRLB-based HBF for near-field ISAC~\cite{Zhou2025CRBRateNearField,Zhao2026NearFieldFDHBF,
Zhang2025NearFieldWidebandCRB} and multi-static localization using the
squared position error bound (SPEB) as the sensing metric~\cite{Yuan2026MultistaticISACHBF}. Beyond CRLB-based formulations, other
communications--sensing tradeoffs have also been considered. For instance,
Zhang \emph{et al.} jointly optimize the reconfigurable intelligent surface
(RIS) and hybrid beamformers by maximizing a weighted sum of the sensing
signal-to-clutter-plus-noise ratio (SCNR) and the minimum communications
SINR~\cite{Zhang2026RISHBFSCNRSINR}. Despite these advances, existing
CRLB-based HBF designs predominantly characterize the
communications--sensing tradeoff through sensing- or communications-centric
constrained formulations, whereas weighted HBF formulations generally
consider other sensing and communications metrics. Consequently, the direct
balancing between the multi-user communications SR and the
multi-target sensing CRLB under practical HBF constraints remains largely
unexplored. Moreover, existing HBF designs often rely on computationally intensive optimization procedures and high-dimensional matrix operations, with representative methods exhibiting cubic or higher-order dependence on the number of transmit antennas~\cite{Wang2022PartiallyConnectedISAC, nguyen2023multiuser}.

Deep unfolding provides a promising approach for reducing the computational
burden of iterative beamforming optimization \cite{shlezinger2024artificial}. By mapping the iterations of a
model-based optimization algorithm into trainable network layers, deep
unfolding preserves the underlying algorithmic structure while allowing
selected optimization parameters to be learned from
data~\cite{
Shlezinger2022ModelBasedOptimization}. This paradigm has been applied to
multi-user precoding~\cite{Hu2021IAIDNN} and HBF
~\cite{Balevi2021UnfoldedHBF,Nguyen2023DeepUnfoldingTHz,
Lavi2023LearnHybridPrecoding,Levy2025PowerAwareLearnedOptimization}. More recently, deep unfolding has been
introduced into ISAC HBF design. Nguyen \emph{et al.} unfold a modified
projected-gradient algorithm for joint communications and sensing HBF with
a beampattern-matching sensing objective~\cite{Nguyen2024UnfoldedJCASHBF}, whereas Wang \emph{et al.} develop a
learning-to-optimize (L2O) framework by unfolding a projected
gradient-descent--ascent algorithm and learning iteration-dependent
optimization parameters for robust ISAC HBF~\cite{Wang2026L2ORobustHBFISAC}. Moreover, the
successive convex approximation (SCA) framework has been unfolded to
minimize the CRLB under SINR and power constraints for fully digital ISAC
beamforming, where adaptive iteration schedules are learned to accelerate
convergence~\cite{Martins2026deep}. Nevertheless, these methods do not
address the direct balancing of the communications SR and sensing
CRLB, whose evaluation and optimization become increasingly demanding for
large antenna arrays. 

\subsection{Contributions}

In this work, we consider a multi-user multi-target monostatic massive
multiple-input multiple-output (MIMO) ISAC system. For this system, the direct SR--CRLB balancing under practical HBF constraints remains largely unexplored, and existing designs scale poorly with the array size. To address these gaps, we first characterize the structure of the formulated problem. We then exploit this structure to develop a shifted successive projection HBF (SSP-HBF) algorithm whose complexity scales linearly with the number of transmit antennas. We further unfold SSP-HBF into Deep-SSP-HBF, which substantially
accelerates convergence while introducing only a few trainable parameters. The main contributions of this work are summarized as follows:
\begin{itemize}
    \item \textit{Fundamental SR--CRLB balancing under general HBF
    architectures:}
     We formulate the direct multi-user SR -- multi-target CRLB tradeoff under a
    general HBF architecture encompassing fully connected, sub-connected, and
    intermediate group-connected phase-shifter networks. Thereby we enable a
    unified assessment of practical HBF constraints.
    \item \textit{Structural characterization of the HBF optimization problem:}
    We first show that every locally optimal solution uses all the full transmit power.
Moreover, although the low-dimensional solution space of fully digital
beamforming does not carry over to HBF, we reveal a compact computational
structure of the problem. Specifically, the SR, the sensing Fisher
information matrix (FIM), and the SR--CRLB gradient can all be evaluated
from a single product between the beamformer and a matrix stacking the
communications channels, sensing steering vectors, and their derivatives,
while all remaining operations involve only small matrices whose sizes
depend on the numbers of users and targets. Hence, the transmit covariance
matrix and other large matrices of the array size are never formed.
    \item \textit{Linear-complexity SSP-HBF design:} Based on the above findings, we propose SSP-HBF, which uses a shift parameter determined by the local curvature to construct a gradient-based shifted beamformer and then projects it onto the hardware-feasible HBF set. We show that the FIM remains uniformly nonsingular along the
    SSP-HBF iterates, which yields finite termination of its backtracking
    safeguard and monotone convergence of the objective. For fixed numbers of users, targets, and RF chains, the
    resulting dominant computational complexity scales linearly with the
    number of transmit antennas.

    \item \textit{Lightweight model-driven deep unfolding:}
   We develop Deep-SSP-HBF by unfolding SSP-HBF into network layers. Instead
of learning the shift parameter directly, each layer learns a bounded factor that
adjusts the shift parameter computed from the local curvature of the current
channel, together with an inertial coefficient. Each layer also replaces
the full hybrid decomposition with only a few alternating iterations, which
we prove still improve the objective, and the learned parameters compensate
for the resulting approximation error. Hence, both the number of iterations
and the per-iteration cost are reduced. Deep-SSP-HBF nearly attains $99\%$
of the long-run SSP-HBF objective improvement with approximately $90.8\%$
fewer iterations and up to $43\times$ lower runtime, and it generalizes well
across tradeoff weights, system dimensions, transmit powers, and array
sizes.
\end{itemize}

Compared with our previous works, the novelty of this paper is as follows.
First, \cite{Fang2026OptimalISAC} considers fully digital SR--CRLB
beamforming, where stationary beamformers lie in a low-dimensional
subspace. This property does not hold under HBF constraints, and we instead
show that the objective and its gradient can be evaluated without forming
any large matrix, leading to an HBF algorithm with linear complexity in the
number of transmit antennas. Second, the two-stage ISAC HBF design
in~\cite{nguyen2023multiuser} has a fully digital stage that scales
cubically with the number of antennas. Third,
\cite{Nguyen2024UnfoldedJCASHBF} unfolds a projected-gradient algorithm
with freely learned step sizes for a beampattern-matching objective, which
is quadratic and smooth. In contrast, the CRLB involves the inverse FIM,
which becomes unbounded as the FIM approaches singularity, and Deep-SSP-HBF
learns only bounded factors that adjust the curvature-based shift, with
stability guaranteed for any learned values.

\textit{Organization:} Section~\ref{System model} presents the system model and problem formulation, Section~\ref{sec: algorithm} develops SSP-HBF, Section~\ref{sec:deep_ssp} introduces Deep-SSP-HBF, Section~\ref{Sec:simulation} presents numerical results, and Section~\ref{Sec:conclusion} concludes the paper.

\textit{Notation:} Bold lowercase and uppercase letters denote vectors and matrices, respectively. The superscripts $(\cdot)^{\T}$ and $(\cdot)^{\H}$ denote the transpose and conjugate transpose, respectively. The operators $\|\cdot\|_{\mathrm F}$, $\operatorname{tr}(\cdot)$, and $\mathbb{E}\{\cdot\}$ denote the Frobenius norm, trace, and expectation, respectively, and $\mathcal{CN}(\mathbf 0,\mathbf R)$ denotes a zero-mean circularly symmetric complex Gaussian distribution with covariance $\mathbf R$. The superscripts $(\cdot)^{*}$ and $(\cdot)^{\dagger}$ denote the complex conjugate and the Moore--Penrose pseudoinverse, respectively. Moreover, $\Re\{\cdot\}$ and $\Im\{\cdot\}$ take the real and imaginary parts, $\angle(\cdot)$ takes the element-wise phase, and $\odot$ denotes the Hadamard product. $\mathbf I_n$ and $\mathbf 1_{m\times n}$ are the $n\times n$ identity and $m\times n$ all-ones matrices, $\operatorname{diag}(\cdot)$ and $\operatorname{blkdiag}(\cdot)$ form (block-)diagonal matrices, $\lambda_{\max}(\cdot)$ and $\lambda_{\min}(\cdot)$ are the largest and smallest eigenvalues of a Hermitian matrix, and $\|\cdot\|_2$ is the spectral norm. For complex matrices, $\langle\mathbf X,\mathbf Y\rangle\triangleq\Re\{\operatorname{tr}(\mathbf X^{\H}\mathbf Y)\}$ denotes the real inner product.

\section{System Model and Problem Formulation}\label{System model}

\subsection{Signal Model}
\label{Sec: tx model}

\begin{figure}[t]
\center
\includegraphics[width=0.5\textwidth]{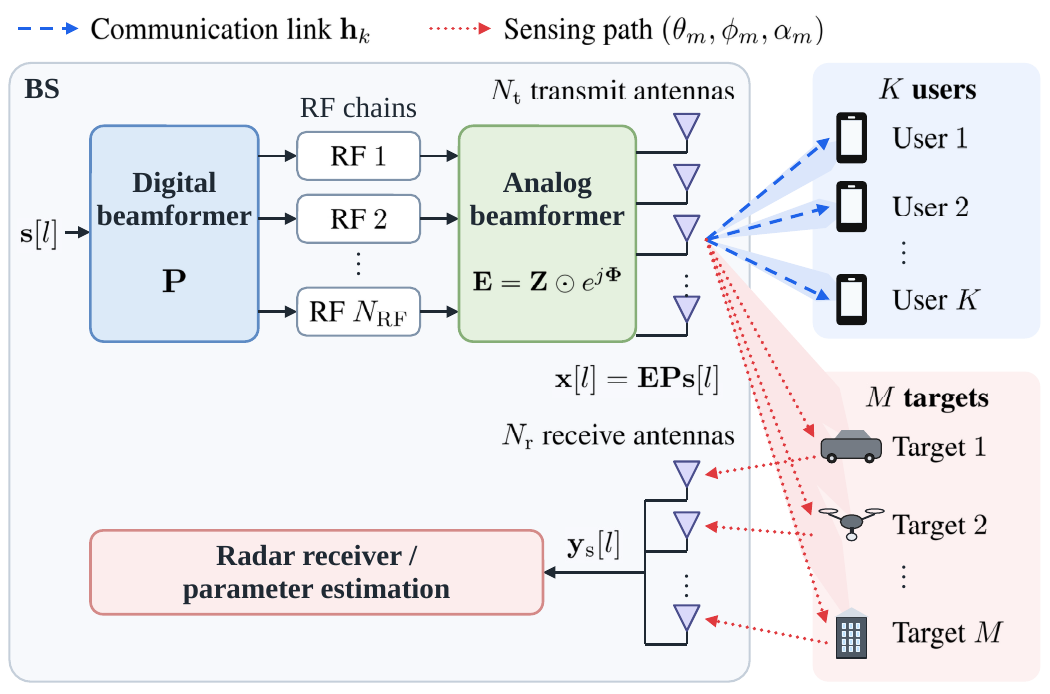}
    \vspace{-2mm}
    \caption{Illustration of the system model.}
    \label{fig:system model}
\end{figure}

We consider a downlink monostatic massive MIMO ISAC system illustrated in Fig.~\ref{fig:system model}. A base station (BS) equipped with $ \Nt $ transmit antennas and $ \Nr $ receive antennas simultaneously serves $K$ single-antenna communications users and senses $M$ point targets. The transmission block contains $L$ symbol intervals. The BS employs a hybrid analog--digital beamforming architecture with $\Nrf$ RF chains.

Let $ \ssb[l]=[s_{ 1}[l],\ldots, s_{ K}[l]]^\T \in \Cs^{K\times 1} $ denote the information-bearing symbol vector at the $l$-th time slot, where $\mathbb E\{\mathbf s[l]\mathbf s^{\H}[l]\}=\mathbf I_K$. The symbol vector is first precoded in the digital domain by digital beamforming matrix $\mathbf P\triangleq [\mathbf p_1,\ldots,\mathbf p_K]\in\mathbb C^{N_{\rm RF}\times K} $ and is then mapped to the antenna array through an analog beamforming matrix $\mathbf E\in\mathbb C^{\Nt\times N_{\rm RF}}$. Accordingly, the transmitted signal is given by
\begin{equation}
     \mathbf x[l]=\mathbf E\mathbf P\mathbf s[l]
    \triangleq \mathbf W\mathbf s[l],
    \label{eq:tx_signal_hbf}
\end{equation}
where $\mathbf W\triangleq \mathbf E\mathbf P
    =[\mathbf w_1,\ldots,\mathbf w_K]
    \in \mathbb C^{N_{\rm t}\times K}$ is the effective transmit beamforming matrix, whose feasible set is
restricted by the hybrid decomposition \(\mathbf W=\mathbf E\mathbf P\). Let $\mathbf R_{\mathbf x}\triangleq \mathbb E\{\mathbf x[l]\mathbf x^\H[l]\}=\mathbf W\mathbf W^\H$ denote the transmit covariance matrix. The average transmit power is then given by $\mathrm{tr}(\mathbf R_{\mathbf x})=\|\mathbf W\|_\rmf^2$.

We consider a general phase-shifter-based HBF architecture with an arbitrary but fixed RF-chain-to-antenna connection pattern, encompassing fully connected, sub-connected, and intermediate group-connected architectures. To model this connection pattern, let \(\mathbf Z\in\{0,1\}^{N_{\rm t}\times N_{\rm RF}}\) be a fixed
binary connection matrix, where \([\mathbf Z]_{n,r}=1\) if the \(r\)-th RF
chain is connected to the \(n\)-th antenna through a phase shifter and
\([\mathbf Z]_{n,r}=0\) otherwise. With a given $\mathbf Z$, the feasible analog beamformers then form the set
\begin{equation}
     \mathcal C \triangleq
    \left\{
    \mathbf Z\odot e^{\mathrm j\bm\Phi}\,\middle|\,
    \bm\Phi\in[0,2\pi)^{N_{\rm t}\times N_{\rm RF}}
    \right\}.
    \label{eq:analog_set}
\end{equation}
For example,
\(\mathbf Z=\mathbf 1_{N_{\rm t}\times N_{\rm RF}}\) gives the fully connected
architecture, a block-diagonal \(\mathbf Z\) gives the sub-connected one, and other fixed masks represent more general connection topologies.

\subsubsection{Communications Model}

Let \(\mathbf h_k\in\mathbb C^{N_{\rm t}\times 1}\) denote the channel from
the BS transmit array to user \(k\). The channels are assumed to be perfectly
known at the BS and remain unchanged during one transmission block. The
received signal at user \(k\) in time slot \(l\) is
\begin{equation}
    y_{k}[l]= \mathbf h_k^\H\mathbf w_{ k}s_{ k}[l] 
    +\sum_{j\neq k}^K\mathbf h_k^\H\mathbf w_js_j[l]+ n_{\rmc k}[l], 
     \label{eq:rx_comm}
\end{equation}
where $ n_{\rmc k}[l]\sim\mathcal{CN}(0,\sigma_{\mathrm{c} k}^2)  $ is additive white Gaussian noise (AWGN) of variance $\sigma_{\mathrm{c} k}^2>0$. Consequently, the achievable rate of user \(k\) in nat/s/Hz is
\begin{equation}\label{eq: uer_rate}
	R_{ k}=\log\left(1+\frac{|\mathbf h_k^\H\mathbf w_{k}|^2}{\sum_{j\neq k}^K|\mathbf h^\H_k\mathbf w_{ j}|^2+\sigma_{\mathrm{c} k}^2}\right). 
\end{equation} 
The communications performance is measured by the sum rate $\sum_{k=1}^K R_k$.

\subsubsection{Radar Sensing Model}
At the radar receiver,
the echo signal in the \(l\)-th time slot is modeled as
\begin{equation}\label{eq:radar_echo_sum}
    \mathbf y_{\mathrm{s}}[l]=\sum_{m=1}^M \alpha_m \mathbf b(\theta_m,\phi_m)\mathbf a^\H(\theta_m,\phi_m)\mathbf x[l]+\mathbf n_{\mathrm{s}}[l],
\end{equation}
where $\alpha_m$ is the complex radar cross-section coefficient of target $m$, \(\mathbf a(\theta_m,\phi_m)\) and
\(\mathbf b(\theta_m,\phi_m)\) denote the transmit and receive steering
vectors, respectively, and \(\mathbf n_{\rm s}[l]\sim
\mathcal{CN}(\mathbf 0,\sigma_{\rm s}^2\mathbf I)\) is the receiver noise. The angles \(\theta_m\) and \(\phi_m\) represent the azimuth and elevation
angles of target \(m\), respectively. For compactness, define $ \mathbf A \triangleq
    [\mathbf a(\theta_1,\phi_1),\ldots,
     \mathbf a(\theta_M,\phi_M)]$, $\mathbf B \!\triangleq\!
    [\mathbf b(\theta_1,\phi_1),\ldots,
     \mathbf b(\theta_M,\phi_M)], $ and $ \bm\Upsilon \!\triangleq\!
    \mathrm{diag}(\alpha_1,\ldots,\alpha_M).$ Then, \eqref{eq:radar_echo_sum} can be rewritten as
\begin{equation}
    \mathbf y_{\rm s}[l]
    =
    \mathbf B\bm\Upsilon\mathbf A^{\H}
    \mathbf W\mathbf s[l]
    +\mathbf n_{\rm s}[l].
    \label{eq:radar_echo_matrix}
\end{equation}

We use the CRLB of the unknown target parameters
\(\bm\omega\triangleq[\bm\theta^{\T},\bm\phi^{\T},\Re\{\bm\alpha\}^{\T},\Im\{\bm\alpha\}^{\T}]^{\T}\in\mathbb R^{4M}\)
as the sensing metric, where \(\bm\theta=[\theta_1,\ldots,\theta_M]^{\T}\),
\(\bm\phi=[\phi_1,\ldots,\phi_M]^{\T}\), and
\(\bm\alpha=[\alpha_1,\ldots,\alpha_M]^{\T}\). The CRLB is determined by the inverse of the FIM. Following the standard complex Gaussian observation model\cite{bekkerman2006target}, the
FIM can be expressed as
\begin{align}\label{eq:CRLB}
		\mathbf F\!=\!  \frac{2L}{\sigma_{\rm s}^2}
		\begin{bmatrix}
			 \Re\{\mathbf F_{11}\}   & \Re\{\mathbf F_{12}\}&\Re\{\mathbf F_{13}\}& -\Im\{\mathbf F_{13}\}\\
			\Re\{\mathbf F_{12}^\T\} &\Re\{\mathbf F_{22}\} & \Re\{\mathbf F_{23}\}& -\Im\{\mathbf F_{23}\}\\
    \Re\{\mathbf F_{13}^\T\} & \Re\{\mathbf F_{23}^\T\} & \Re\{\mathbf F_{33}\}&-\Im\{\mathbf F_{33}\}\\
    -\Im\{\mathbf F_{13}^\T\} &-\Im\{ \mathbf F_{23}^\T\} &-\Im\{ \mathbf F_{33}^\T\}& \Re\{\mathbf F_{33}\}
		\end{bmatrix},
\end{align}
where the submatrices $\mathbf F_{ij}$ are determined based on
\(\mathbf W\mathbf W^{\H}\), the steering matrices, and their first-order
derivatives with respect to the target angles, collected in
\begin{equation}
    \dot{\mathbf A}_{\bm\theta}
    \triangleq
    \Big[\frac{\partial\mathbf a(\theta_m,\phi_m)}{\partial\theta_m}\Big]_{m=1}^{M},
    \quad
    \dot{\mathbf A}_{\bm\phi}
    \triangleq
    \Big[\frac{\partial\mathbf a(\theta_m,\phi_m)}{\partial\phi_m}\Big]_{m=1}^{M},
\label{eq:steering_derivatives}
\end{equation}
and \(\dot{\mathbf B}_{\bm\theta}\) and \(\dot{\mathbf B}_{\bm\phi}\) are
defined analogously with \(\mathbf b(\cdot,\cdot)\) in place of
\(\mathbf a(\cdot,\cdot)\). Define $\mathbf A_{0}\triangleq\mathbf A,
\mathbf A_{\bm\theta}\triangleq\dot{\mathbf A}_{\bm\theta},
\mathbf A_{\bm\phi}\triangleq\dot{\mathbf A}_{\bm\phi},$ and, analogously, $\mathbf B_{0}\triangleq\mathbf B,
\mathbf B_{\bm\theta}\triangleq\dot{\mathbf B}_{\bm\theta},
\mathbf B_{\bm\phi}\triangleq\dot{\mathbf B}_{\bm\phi}$. Stacking these matrices as $\bar{\mathbf A}
\triangleq
[\mathbf A_{0},\mathbf A_{\bm\theta},\mathbf A_{\bm\phi}]
\in\mathbb C^{N_{\rm t}\times3M},
\bar{\mathbf B}
\triangleq
[\mathbf B_{0},\mathbf B_{\bm\theta},\mathbf B_{\bm\phi}]
\in\mathbb C^{N_{\rm r}\times3M}$,
we define
\begin{equation}
    \bm\Gamma\triangleq
    \bar{\mathbf A}^{\H}\mathbf R_{\mathbf x}\bar{\mathbf A},
    \qquad
    \bm\Xi\triangleq
    \bar{\mathbf B}^{\H}\bar{\mathbf B}.
    \label{eq:gram}
\end{equation}
Their \(M\times M\) blocks are denoted by
\(\bm\Gamma_{uv}\triangleq\mathbf A_u^{\H}\mathbf R_{\mathbf x}\mathbf A_v\)
and \(\bm\Xi_{uv}\triangleq\mathbf B_u^{\H}\mathbf B_v\) for
\(u,v\in\{0,\bm\theta,\bm\phi\}\), where the subscript \(0\) denotes the original steering matrix
without differentiation. For example,
\(\bm\Gamma_{0\bm\theta}
=\mathbf A^{\H}\mathbf R_{\mathbf x}
\dot{\mathbf A}_{\bm\theta}\) and
\(\bm\Xi_{\bm\theta 0}
=\dot{\mathbf B}_{\bm\theta}^{\H}\mathbf B\). Each submatrix \(\mathbf F_{ij}\) is a Hadamard combination of the blocks of
\(\bm\Gamma\) and \(\bm\Xi\), given in \eqref{FIM:blocks} and derived in
Appendix~\ref{App:derivation of FIM}.

Since \(\mathbf R_{\mathbf x}=\mathbf W\mathbf W^\H\), we have
\begin{equation}
    \bm\Gamma=\bm\Psi\bm\Psi^\H,
    \qquad
    \bm\Psi\triangleq\bar{\mathbf A}^\H\mathbf W\in\mathbb C^{3M\times K},
    \label{eq:Psi}
\end{equation}
so that, by \eqref{FIM:blocks}, the FIM depends on \(\mathbf W\) only
through \(\bm\Psi\). Since \(\bm\Xi\) depends only on the target parameters and array
geometry, it is computed once for a given sensing scenario and reused in all
iterations. Hence, the FIM is obtained from \(\bm\Psi\) and \(\bm\Gamma\)
without forming the \(N_{\rm t}\times N_{\rm t}\) transmit covariance
\(\mathbf R_{\mathbf x}=\mathbf W\mathbf W^{\H}\).

The sensing accuracy is evaluated by $ \mathrm{tr}\left(\mathbf F^{-1}\right)$, which gives the sum of the CRLBs of the unknown parameters in \(\bm\omega\). Following standard CRLB-based transmit-design models~\cite{Liu2022CRBOptimization}, the target parameters are treated as given nominal values when evaluating the FIM. We further assume perfect isolation between the transmit and receive arrays.

\subsection{Problem Formulation}

We aim to jointly design the analog beamformer $\mathbf E$ and the digital
beamformer $\mathbf P$ to balance communications throughput and sensing
accuracy. To account for the competing communications and sensing objectives,
we adopt a weighted scalarization and introduce the effective beamformer
$\mathbf W=\mathbf E\mathbf P$ as an auxiliary variable. The resulting hybrid
ISAC beamforming problem is formulated as
\begin{subequations}\label{P1}
\begin{align}
    \max_{\mathbf E,\mathbf P,\mathbf W}\quad
    & \delta_{\rm c}\sum_{k=1}^K R_k
    -\delta_{\rm s}\mathrm{tr}\!\left(\mathbf F^{-1}\right)
    \\
    \text{s.t.}\quad
    & \mathbf W=\mathbf E\mathbf P, \label{P1C1}\\
    & \mathbf E\in\mathcal C, \label{P1C2}\\
    & \|\mathbf W\|_{\rm F}^2\le P_{\rm t}, \label{P1C3}
\end{align}
\end{subequations}
where $P_{\rm t}$ is the transmit-power budget, while
$\delta_{\rm c}\ge 0$ and $\delta_{\rm s}>0$ are weighting factors
controlling the relative emphasis on communications and sensing, respectively.
Varying their relative values yields different communications--sensing
operating points, including the sensing-only case $\delta_{\rm c}=0$. We
require $\delta_{\rm s}>0$ so that the objective is finite only when
$\mathbf F$ is nonsingular, i.e., when all target parameters in
$\bm\omega$ are identifiable. Communications-dominant operating points are
obtained as $\delta_{\rm c}/\delta_{\rm s}$ grows large.

Compared with fully digital beamforming, problem~\eqref{P1} involves the
hybrid factorization $\mathbf W=\mathbf E\mathbf P$ and the nonconvex analog
constraint $\mathbf E\in\mathcal C$, so that an arbitrary $\mathbf W$ need not
admit a feasible decomposition, while the objective is highly nonconvex due to
the coupled SINR terms and the inverse FIM.

\section{Shifted Successive Projection for Hybrid ISAC Beamforming}
\label{sec: algorithm}

In this section, we develop the proposed SSP-HBF algorithm for
solving~\eqref{P1}, which constructs a shifted beamformer and
approximately projects it onto the feasible HBF set.

\subsection{Full-Power Property}
\label{subsec:full_power_preprocessing}

\begin{lemma}
\label{lem:full power}
Any locally optimal solution
\((\mathbf E^\star,\mathbf P^\star,\mathbf W^\star)\) of problem~\eqref{P1}
must utilize the entire transmit-power budget, i.e.,
\(\|\mathbf W^\star\|_{\rm F}^{2}=P_{\rm t}\).
Consequently, problem~\eqref{P1} is equivalent to

\begin{subequations}\label{P1:boundary}
 \begin{align}
     \max_{\mathbf E,\mathbf P,\mathbf W}\,\, &\delta_\rmc\sum_{k=1}^K R_k-\delta_\rms \mathrm{tr}(\mathbf{F}^{-1})\\
     \text{s.t.}\,\, & \eqref{P1C1},\eqref{P1C2},\\
   \label{P1bC3}  &\|\mathbf W\|_\rmf^2= P_{\rm t}.
 \end{align}
 \end{subequations}
\end{lemma}
\begin{IEEEproof}
   Please see Appendix \ref{app:full power}.
\end{IEEEproof}

The constant-norm property in Lemma~\ref{lem:full power} facilitates the
construction of the shifted surrogate below. We denote the feasible set
of~\eqref{P1:boundary} in terms of the effective beamformer by
\(\Wset\triangleq\{\mathbf W=\mathbf E\mathbf P\mid\mathbf E\in\mathcal C,\
\|\mathbf W\|_{\rm F}^2=P_{\rm t}\}\).

\subsection{Shifted First-Order Surrogate} \label{sec:surrogate construction}
 
Problem~\eqref{P1:boundary} remains highly nonconvex due to the coupled SR
and CRLB terms and the hybrid factorization. Let
\(f(\mathbf W)\triangleq f_{\rm c}(\mathbf W)+f_{\rm s}(\mathbf W)\), where
\(f_{\rm c}\triangleq\delta_{\rm c}\sum_{k=1}^{K}R_k\) and
\(f_{\rm s}\triangleq-\delta_{\rm s}\operatorname{tr}(\mathbf F^{-1})\), and set
\(f(\mathbf W)=-\infty\) whenever \(\mathbf F(\mathbf W)\) is singular. For an
iterate \(\mathbf W^{[t]}\) and a shift \(\lambda^{[t]}>0\), consider the
quadratic model
\begin{align}
    q^{[t]}(\mathbf W)
    \triangleq\,
    &f(\mathbf W^{[t]})
    +
    \left\langle
        \nabla f(\mathbf W^{[t]}),
        \mathbf W-\mathbf W^{[t]}
    \right\rangle
    \nonumber\\
    &-
    \frac{\lambda^{[t]}}{2}
    \left\|
        \mathbf W-\mathbf W^{[t]}
    \right\|_{\rm F}^{2},
    \label{eq:quadratic_model}
\end{align}
which is tight at \(\mathbf W^{[t]}\) and lower-bounds \(f\) near
\(\mathbf W^{[t]}\) whenever \(\lambda^{[t]}\) exceeds a local Lipschitz
constant of \(\nabla f\) (Section~\ref{sec:convergence}). Such a bound cannot
hold globally with a finite shift, because \(\operatorname{tr}(\mathbf F^{-1})\)
is unbounded as \(\mathbf F\) approaches singularity, e.g., for beamformers
nearly orthogonal to the steering vectors and their derivatives. Since
\(\|\mathbf W-\mathbf W^{[t]}\|_{\rm F}^2=2P_{\rm t}-2\langle\mathbf W^{[t]},\mathbf W\rangle\)
on \(\Wset\), \eqref{eq:quadratic_model} reduces on the feasible set to
\begin{equation}
    q^{[t]}(\mathbf W)
    =
    \left\langle
    \nabla f(\mathbf W^{[t]})
    +\lambda^{[t]}\mathbf W^{[t]},
    \mathbf W
    \right\rangle
    +\widehat C^{[t]},
    \label{eq:general linear lower bound}
\end{equation}
where \(\widehat C^{[t]}\) is independent of \(\mathbf W\), i.e., a linear
function of \(\mathbf W\). Its construction requires the following gradient.

\begin{theorem}
\label{the:gradient}
Let \(\mathbf H\triangleq[\mathbf h_1,\ldots,\mathbf h_K]\in\mathbb C^{N_{\rm t}\times K}\) and $\mathbf V
\triangleq
[\mathbf H,\bar{\mathbf A}]
\in\mathbb C^{N_{\rm t}\times(K+3M)}$. The Euclidean gradient of \(f(\mathbf W)\) can be expressed as
\begin{equation}
\nabla_{\mathbf W}f(\mathbf W)
=
\mathbf V
\left(
\bm\Omega_1+
\bm\Omega_2\mathbf V^{\H}\mathbf W
\right),
\label{eq:implicit_gradient}
\end{equation}
where
\begin{equation}
\bm\Omega_1
\triangleq
\begin{bmatrix}
2\delta_{\rm c}\bm\Sigma_1\\
\mathbf 0_{3M\times K}
\end{bmatrix},
\qquad
\bm\Omega_2
\triangleq
\begin{bmatrix}
-2\delta_{\rm c}\bm\Sigma_2 & \mathbf 0_{K\times3M}\\
\mathbf 0_{3M\times K} & 2\delta_{\rm s}\bm\Sigma_3
\end{bmatrix}.
\label{eq:omega12}
\end{equation}
Here, \(\bm\Sigma_1,\bm\Sigma_2\in\mathbb C^{K\times K}\)
are diagonal matrices associated with the communications gradient,
whereas
\(\bm\Sigma_3\in\mathbb C^{3M\times3M}\) is a generally dense
Hermitian matrix associated with the sensing gradient. Their explicit
expressions are provided in Appendix~\ref{app:gradient}.
Consequently, the gradient $ \nabla_{\mathbf W}f(\mathbf W)$ lies in the the range space of $\mathbf V$.
\end{theorem}

\begin{IEEEproof}
Please see Appendix~\ref{app:gradient}.
\end{IEEEproof}

\begin{remark}
\label{rem:fundamental_low_dimensional_structure}
For fully digital beamforming with only a power constraint, stationary
solutions lie in the range space of $\mathbf V$, which enables the parameterization
\(\mathbf W=\mathbf V\mathbf P\), i.e., a \emph{solution-space
reduction}~\cite{Fang2026OptimalISAC}. Under HBF constraints, this
parameterization generally no longer holds. Nevertheless, evaluating
\eqref{eq:implicit_gradient} from right to left avoids any
\(N_{\rm t}\times N_{\rm t}\) matrix, i.e., a \emph{computation-space
reduction}. Moreover, the first \(K\) rows of \(\mathbf V^\H\mathbf W\) are
\(\mathbf H^\H\mathbf W\), which determine the SINRs, and its last \(3M\) rows
are \(\bm\Psi\) in \eqref{eq:Psi}, which determines the FIM. Hence, a single
product \(\mathbf V^\H\mathbf W\) per iteration suffices to obtain the SR, the
FIM, and the gradient.
\end{remark}

Since a local Lipschitz constant of \(\nabla f\) is difficult to determine,
we approximate \(\lambda^{[t]}\) from the quadratic coefficient
\(\mathbf V\bm\Omega_2^{[t]}\mathbf V^\H\) in \eqref{eq:implicit_gradient} and
enlarge it by backtracking when necessary. This coefficient is not the
Hessian of \(f\), because \(\bm\Omega_1\) and \(\bm\Omega_2\) depend on
\(\mathbf W\), but it provides an inexpensive, instance-adaptive estimate of
the local curvature scale. To avoid an \(N_{\rm t}\times N_{\rm t}\)
eigendecomposition, let \(\mathbf V=\mathbf U_{\mathbf V}\mathbf R_{\mathbf V}\) be the compact QR
decomposition with \(\mathbf U_{\mathbf V}^\H\mathbf U_{\mathbf V}=\mathbf I_d\) and
\(d=\mathrm{rank}(\mathbf V)\), computed once. Since
\(\mathbf V\bm\Omega_2^{[t]}\mathbf V^\H=\mathbf U_{\mathbf V}(\mathbf R_{\mathbf V}\bm\Omega_2^{[t]}\mathbf R_{\mathbf V}^\H)\mathbf U_{\mathbf V}^\H\),
both matrices share their nonzero eigenvalues, and we set
\begin{equation}
    \lambda^{[t]}
    = \big\|\mathbf R_{\mathbf V}\bm\Omega_2^{[t]}\mathbf R_{\mathbf V}^\H\big\|_2,
    \label{eq:shift}
\end{equation}
i.e., the largest eigenvalue magnitude of the Hermitian matrix
\(\mathbf R_{\mathbf V}\bm\Omega_2^{[t]}\mathbf R_{\mathbf V}^\H\).

By \eqref{eq:general linear lower bound}, each iteration solves
\begin{equation}
    \max_{\mathbf W\in\Wset}\
    \Re\big\{\operatorname{tr}\big(\mathbf W^\H\mathbf W_{\rm f}^{[t]}\big)\big\},
    \label{P2:subproblem}
\end{equation}
where the shifted beamformer is
\begin{equation}
    \mathbf W_{\rm f}^{[t]}
    \triangleq
    \mathbf V
    \left(
    \bm\Omega_1^{[t]}
    +
    \bm\Omega_2^{[t]}\mathbf V^\H\mathbf W^{[t]}
    \right)
    +
    \lambda^{[t]}\mathbf W^{[t]}.
    \label{eq:target_FD_beamformer}
\end{equation}
Problem~\eqref{P2:subproblem} has a linear objective but remains nonconvex
due to the analog constraint and the bilinear coupling
\(\mathbf W=\mathbf E\mathbf P\).

\subsection{Hybrid Beamformer Decomposition}
\label{sec: SGPI method}

Since \(\|\mathbf E\mathbf P\|_{\rm F}^2=P_{\rm t}\) on \(\Wset\), expanding
\(\|\mathbf E\mathbf P-\mathbf W_{\rm f}^{[t]}\|_{\rm F}^2\) shows that
\eqref{P2:subproblem} is equivalent to minimizing this distance over
\(\mathbf E\in\mathcal C\) subject to the power constraint. Following
\cite{Yu2016AltMinHBF}, we first solve the least-squares fitting problem
without the power constraint by alternately updating \(\mathbf P\) and
\(\mathbf E\), and then rescale \(\mathbf P\). Since
\(\{\mathbf E\mathbf P\mid\mathbf E\in\mathcal C\}\) is a cone, the rescaling
preserves the direction of the fitted beamformer, and
Lemma~\ref{lem:projection} shows that, with a warm start, the normalized
output never decreases the objective of \eqref{P2:subproblem}. With \(t\)
fixed, the superscripts \((i)\) and \((i,n)\) index the alternating iterations
and the analog updates within them, respectively.

\subsubsection{Digital Beamformer Update}
Given \(\mathbf E^{(i-1)}\), the least-squares solution is
\begin{equation}
\label{Update P}
    \mathbf P^{(i)}
    =
    \big(\mathbf E^{(i-1)}\big)^\dagger\mathbf W_{\rm f}^{[t]},
\end{equation}
where \((\cdot)^\dagger\) denotes the Moore--Penrose pseudoinverse.

\subsubsection{Analog Beamformer Update}
Given \(\mathbf P^{(i)}\), let
\(\mathbf C_1^{(i)}\triangleq\mathbf W_{\rm f}^{[t]}\mathbf P^{(i)\H}\),
\(\mathbf C_2^{(i)}\triangleq\mathbf P^{(i)}\mathbf P^{(i)\H}\), and
\begin{equation}
    \mathbf D^{(i)}\triangleq\varrho^{(i)}\mathbf I-\mathbf C_2^{(i)},\quad
    \varrho^{(i)}\triangleq\lambda_{\max}\big(\mathbf C_2^{(i)}\big).
    \label{eq:analog_shift}
\end{equation}
Since \(\|\mathbf E\|_{\rm F}^2\) is constant over \(\mathcal C\), adding
\(\varrho^{(i)}\|\mathbf E\|_{\rm F}^2\) does not change the optimizer, and
the analog subproblem becomes
\begin{equation}
\label{P_analog_ref}
    \max_{\mathbf E\in\mathcal C}\
    2\Re\big\{\operatorname{tr}\big(\mathbf E\mathbf C_1^{(i)\H}\big)\big\}
    +\operatorname{tr}\big(\mathbf E\mathbf D^{(i)}\mathbf E^\H\big),
\end{equation}
whose quadratic term is convex because \(\mathbf D^{(i)}\succeq\mathbf 0\).
Starting from \(\mathbf E^{(i,0)}=\mathbf E^{(i-1)}\), maximizing its tight
linear minorizer at \(\mathbf E^{(i,n)}\) is separable over the entries of
\(\mathbf E\) and yields
\begin{equation}
\label{Update E}
    \mathbf E^{(i,n+1)}
    =
    \mathbf Z
    \odot
    \exp\Big\{
        \mathrm j\angle\Big(\mathbf C_1^{(i)}+\mathbf E^{(i,n)}\mathbf D^{(i)}\Big)
    \Big\},
\end{equation}
where \(\angle(\cdot)\) is the element-wise phase, and the mask \(\mathbf Z\)
keeps unavailable connections at zero. Let \(I_{\rm AO}\) and \(I_{\rm in}\) denote the maximum numbers of
alternating-decomposition iterations and inner analog updates,
respectively. After at most \(I_{\rm in}\) such updates,
the last inner iterate is taken as \(\mathbf E^{(i)}\). The two updates are
alternated until the decomposition error converges or \(i=I_{\rm AO}\), and
the output is normalized as
\begin{equation}
\label{eq:digital_normalization}
    \mathbf P^{(i)}
    \leftarrow
    \sqrt{P_{\rm t}}\,\mathbf P^{(i)}/\|\mathbf E^{(i)}\mathbf P^{(i)}\|_{\rm F},
\end{equation}
as summarized in Algorithm~\ref{alg:subproblem}.

\begin{algorithm}[t]
    
	\textbf{Initialize:}  Set \(i\leftarrow0\), \(\mathbf E^{(0)}=\mathbf E^{[t]}\) in
Algorithm~\ref{alg: SSP-HBF}\;
	\Repeat{\(\|\mathbf E^{(i)}\mathbf P^{(i)}-\mathbf W_{\rm f}^{[t]}\|_{\rm F}^{2}\)
converges or \(i=I_{\rm AO}\)}{
		$i\leftarrow i+1$\;
		Compute $\mathbf P^{(i)}$ by \eqref{Update P}\;
        Obtain $\mathbf E^{(i)}$ using at most $I_{\rm in}$ updates in \eqref{Update E}\;
	}
    Rescale $\mathbf P^{(i)}$ by \eqref{eq:digital_normalization}\;
    Output $(\mathbf E_{+},\mathbf P_{+})=(\mathbf E^{(i)},\mathbf P^{(i)})$\;
	\caption{Alternating Hybrid Beamformer Decomposition for
\eqref{P2:subproblem}}
	\label{alg:subproblem}
\end{algorithm}

\subsection{Overall SSP-HBF Algorithm}
\label{sec:overall_ssp}

Starting from a feasible
$\mathbf W^{[0]}=\mathbf E^{[0]}\mathbf P^{[0]}$ with a nonsingular FIM, each
outer iteration of the proposed SSP-HBF algorithm forms the shifted beamformer
\eqref{eq:target_FD_beamformer} from the compact gradient
\eqref{eq:implicit_gradient} and the shift \eqref{eq:shift}, and
approximately projects it onto the feasible HBF set by
Algorithm~\ref{alg:subproblem}, warm-started from \(\mathbf E^{[t]}\). The
candidate is accepted if it does not decrease the objective. Otherwise, the
shift is increased as \(\lambda^{[t]}\leftarrow\tau\lambda^{[t]}\) with
\(\tau>1\), up to \(I_{\rm bt}^{\max}\) times, where \(I_{\rm bt}^{\max}\) denotes the maximum number of candidate trials
allowed per outer iteration. If no candidate is accepted,
the algorithm terminates, since repeating the deterministic iteration would
not change the outcome. The procedure is summarized in
Algorithm~\ref{alg: SSP-HBF}.

Unlike successive convex approximation, which solves a sequence of convex
surrogate subproblems, SSP-HBF separates each outer iteration into
constructing a shifted fully digital beamformer from the compact SR--CRLB
gradient and approximately projecting it onto the hardware-feasible HBF set,
thereby exploiting the compact gradient structure while explicitly accounting
for the analog connection constraints.

\begin{algorithm}[t]
 
    \textbf{Initialize:} Choose feasible $\mathbf E^{[0]}\in\mathcal C$ and
    $\mathbf P^{[0]}$\;
    Set $\mathbf W^{[0]}=\mathbf E^{[0]}\mathbf P^{[0]}$
    and $t\leftarrow0$\;

    \Repeat{convergence of the objective value in
    Problem~\eqref{P1}}{
        Compute $\nabla f(\mathbf W^{[t]})$ by
        \eqref{eq:implicit_gradient}, and $\lambda^{[t]}$ by \eqref{eq:shift}\;

        \Repeat{a candidate is accepted or
    \(I_{\rm bt}^{\max}\) trials are reached}{
            Construct $\mathbf W_{\rm f}^{[t]}$
            according to \eqref{eq:target_FD_beamformer}\;

            Obtain a candidate
            $(\mathbf E_{+},\mathbf P_{+})$
            using Algorithm~\ref{alg:subproblem}\;
            Set $\mathbf W_{+}=\mathbf E_{+}\mathbf P_{+}$\;

             \eIf{\(f(\mathbf W_{+})\geq f(\mathbf W^{[t]})\)}
        {
            Accept the candidate\;
        }
        {
            \(\lambda^{[t]}
            \leftarrow\tau\lambda^{[t]}\)\;
        }
        }

        \If{a candidate was accepted}
    {
        \((\mathbf E^{[t+1]},\mathbf P^{[t+1]})
        \leftarrow(\mathbf E_{+},\mathbf P_{+})\)\;
        \(t\leftarrow t+1\)\;
    }
    }

    \caption{Proposed SSP-HBF algorithm for solving \eqref{P1}}
    \label{alg: SSP-HBF}
\end{algorithm}

\subsection{Convergence Analysis}
\label{sec:convergence}

Algorithm~\ref{alg: SSP-HBF} accepts a candidate \(\mathbf W_{+}\) only if
\(f(\mathbf W_{+})\ge f(\mathbf W^{[t]})\). Since
accepted candidates do not decrease the objective and rejected ones leave
the iterate unchanged, all iterates remain in the superlevel set
\begin{equation}
    \Sset\triangleq\left\{\mathbf W\in\Wset \,\middle|\, f(\mathbf W)\ge f(\mathbf W^{[0]})\right\}.
    \label{eq:superlevel_set}
\end{equation}
The next lemma shows that the FIM is uniformly nonsingular on \(\Sset\) and
that \(f\) is uniformly smooth around it. This turns the observation that the
iterates never approach a singular FIM into a guarantee.

\begin{lemma}
\label{lem:local_smoothness}
Let \(\delta_{\rm s}>0\), let \(\mathbf W^{[0]}\in\Wset\) satisfy
\(\mathbf F(\mathbf W^{[0]})\succ\mathbf 0\), and define
\(\bar R\triangleq\sum_{k=1}^{K}\log\!\big(1+P_{\rm t}\|\mathbf h_k\|^2/\sigma_{{\rm c}k}^2\big)\). Then:
\begin{enumerate}[(a)]
    \item for all \(\mathbf W\in\Sset\),
    \(\lambda_{\min}(\mathbf F(\mathbf W))\ge\mu_0\triangleq\delta_{\rm s}/\big(\delta_{\rm c}\bar R-f(\mathbf W^{[0]})\big)>0\), and
    \item there exist constants \(r_0>0\), \(g_{\max}<\infty\), and \(L_{\rm f}<\infty\)
    such that for every \(\mathbf W'\in\Sset\),
    \(\|\nabla f(\mathbf W')\|_{\rm F}\le g_{\max}\), and for every
    \(\mathbf W\) with \(\|\mathbf W-\mathbf W'\|_{\rm F}\le r_0\),
    \(\mathbf F(\mathbf W)\succeq(\mu_0/2)\mathbf I\) and
    \begin{align}
        f(\mathbf W)
        \ge\,&
        f(\mathbf W')
        +\left\langle\nabla f(\mathbf W'),\mathbf W-\mathbf W'\right\rangle
        \nonumber\\
        &-\frac{L_{\rm f}}{2}\left\|\mathbf W-\mathbf W'\right\|_{\rm F}^{2}.
        \label{eq:local_descent_lemma}
    \end{align}
    These constants depend only on the fixed communications and sensing
model parameters, the power budget, the objective weights, and
\(f(\mathbf W^{[0]})\).
\end{enumerate}
\end{lemma}
\begin{IEEEproof}
Please see Appendix~\ref{app:local_smoothness}.
\end{IEEEproof}

Algorithm~\ref{alg:subproblem} solves the nonconvex subproblem
\eqref{P2:subproblem} only approximately, even when run to convergence, and
finite inner iterations introduce additional error. The following lemma
shows that such an inexact decomposition still yields a valid ascent step.
\begin{lemma}
\label{lem:projection}
Let \(\mathbf W^{[t]}=\mathbf E^{[t]}\mathbf P^{[t]}\in\Wset\) with
\(\mathbf F(\mathbf W^{[t]})\succ\mathbf 0\), let \(\lambda^{[t]}>0\), and let
\(\mathbf W_{+}\) be the output of Algorithm~\ref{alg:subproblem} initialized with
\(\mathbf E^{(0)}=\mathbf E^{[t]}\), for any \(I_{\rm AO},I_{\rm in}\ge1\) and
even if \(\varrho^{(i)}\) in \eqref{eq:analog_shift} is replaced by any upper
bound on \(\lambda_{\max}(\mathbf C_2^{(i)})\). Then
\(\mathbf W_{+}\in\Wset\) and
\begin{enumerate}[(a)]
    \item \(\big\langle\mathbf W_{+},\mathbf W_{\rm f}^{[t]}\big\rangle\ge\big\langle\mathbf W^{[t]},\mathbf W_{\rm f}^{[t]}\big\rangle\), and
    \item with \(\bm\Delta\triangleq\mathbf W_{+}-\mathbf W^{[t]}\),
    \(\big\langle\nabla f(\mathbf W^{[t]}),\bm\Delta\big\rangle\ge\frac{\lambda^{[t]}}{2}\|\bm\Delta\|_{\rm F}^{2}\),
    and hence \(\|\bm\Delta\|_{\rm F}\le2\|\nabla f(\mathbf W^{[t]})\|_{\rm F}/\lambda^{[t]}\).
\end{enumerate}
\end{lemma}
\begin{IEEEproof}
Please see Appendix~\ref{app:projection}.
\end{IEEEproof}

Thus, the shift \(\lambda^{[t]}\) controls the step length.

\begin{proposition}
\label{prop:convergence}
Suppose that \(\mathbf F(\mathbf W^{[0]})\succ\mathbf 0\) and that
Algorithm~\ref{alg:subproblem} is warm-started as in
Lemma~\ref{lem:projection}. Let \(r_0\), \(g_{\max}\), and \(L_{\rm f}\)
be as defined in Lemma~\ref{lem:local_smoothness}, and define $\lambda_{\rm th}\triangleq
\max\left\{L_{\rm f},\frac{2g_{\max}}{r_0}\right\}$. Then:
\begin{enumerate}[(i)]
    \item at every iteration, any shift \(\lambda^{[t]}\ge\lambda_{\rm th}\)
    yields a candidate with \(f(\mathbf W_{+})\ge f(\mathbf W^{[t]})\), so
    that, starting from a positive shift in \eqref{eq:shift}, a candidate
    is accepted after at most
    \(\max\{0,\lceil\log_\tau(\lambda_{\rm th}/\lambda^{[t]})\rceil\}\)
    backtracking steps, and
    \item the sequence \(\{f(\mathbf W^{[t]})\}\) is nondecreasing and converges.
\end{enumerate}
\end{proposition}

\begin{IEEEproof}
Fix \(t\) and \(\lambda^{[t]}\ge\lambda_{\rm th}\), and let
\(\bm\Delta=\mathbf W_{+}-\mathbf W^{[t]}\). Since
\(\mathbf W^{[t]}\in\Sset\), Lemma~\ref{lem:projection}(b) and
Lemma~\ref{lem:local_smoothness}(b) yield
\(\|\bm\Delta\|_{\rm F}\le2g_{\max}/\lambda^{[t]}\le r_0\), so that
\eqref{eq:local_descent_lemma} applies with \(\mathbf W'=\mathbf W^{[t]}\).
Combining it with Lemma~\ref{lem:projection}(b), we have
\(f(\mathbf W_{+})\ge f(\mathbf W^{[t]})+\frac{\lambda^{[t]}-L_{\rm f}}{2}\|\bm\Delta\|_{\rm F}^{2}
\ge f(\mathbf W^{[t]})\). Since the shift is multiplied by \(\tau>1\) after each rejection,
after \(q\) rejections it is equal to \(\tau^q\lambda^{[t]}\).
Therefore, choosing $q\geq
\left\lceil
\log_{\tau}\!\left(\frac{\lambda_{\rm th}}
{\lambda^{[t]}}\right)
\right\rceil_{+}$ ensures that \(\tau^q\lambda^{[t]}\geq\lambda_{\rm th}\), at which
point the candidate is accepted. This proves (i). For (ii), the objective sequence is
nondecreasing by construction and bounded above by
\(\delta_{\rm c}\bar R\), because \(\sum_kR_k\le\bar R\) and
\(f_{\rm s}\le0\).
\end{IEEEproof}

\subsection{Computational Complexity Analysis}
\label{sec:complexity}

Let \(r_{\rm V}=K+3M\), \(S=\|\mathbf Z\|_0\), and let
\(I_{\rm out}\), \(I_{\rm bt}\), \(I_{\rm AO}\), and \(I_{\rm in}\)
denote the numbers of outer iterations, average candidate trials per outer
iteration, alternating-decomposition iterations, and inner analog updates,
respectively. In the shifted-beamformer construction of
Algorithm~\ref{alg: SSP-HBF}, evaluating
\eqref{eq:implicit_gradient} requires the products
\(\mathbf V^\H\mathbf W\) and
\(\mathbf V(\bm\Omega_1+\bm\Omega_2\mathbf V^\H\mathbf W)\), each costing
\(\mathcal O(\Nt K r_{\rm V})\), while computing the shift
\eqref{eq:shift} costs \(\mathcal O(r_{\rm V}^3)\). The compact QR
decomposition of \(\mathbf V\) costs \(\mathcal O(\Nt r_{\rm V}^2)\)
only once.

For each candidate, the digital update \eqref{Update P} and one analog
update \eqref{Update E} in Algorithm~\ref{alg:subproblem} require
\(\mathcal O(\Nt\Nrf^2+\Nt\Nrf K+\Nrf^3)\) and
\(\mathcal O(S(K+\Nrf))\) operations, respectively. The acceptance test
requires one additional objective evaluation with complexity
\(\mathcal O(\Nt K r_{\rm V}+r_{\rm V}^2K+M^3)\). Since
\(r_{\rm V}^2K\) and \(M^3\) are dominated by \(r_{\rm V}^3\), a
conservative overall bound is
\begin{align*}
\mathcal O\Big(&
\Nt r_{\rm V}^2+
I_{\rm out}I_{\rm bt}\big[
r_{\rm V}^3+\Nt K r_{\rm V}
\nonumber\\
&+I_{\rm AO}\big(
\Nt\Nrf(\Nrf+K)+\Nrf^3
+I_{\rm in}S(K+\Nrf)
\big)
\big]
\Big).
\label{eq:overall_complexity}
\end{align*}
For fully connected and sub-connected architectures,
\(S=\Nt\Nrf\) and \(S=\Nt\), respectively. Hence, for fixed
\(K\), \(M\), \(\Nrf\), and iteration budgets, the complexity scales
linearly with \(\Nt\).

A widely adopted alternative is the two-stage
approach~\cite{Qi2022HybridISAC,Yu2016AltMinHBF,Nguyen2023DeepUnfoldingTHz,nguyen2023multiuser},
which first obtains a fully digital beamformer and then approximates it by
an HBF decomposition. Its decomposition scales linearly with \(\Nt\), but
the fully digital stage is typically performed by general-purpose methods
that do not exploit the structure of the beamforming problem, and it thus
dominates the overall complexity, e.g., \(\mathcal O(\Nt^3)\)
in~\cite{nguyen2023multiuser}. Moreover, since the decomposition does not
optimize the original objective, it may incur substantial performance loss.
In contrast, by exploiting the compact structure in
Theorem~\ref{the:gradient}, SSP-HBF has linear complexity in \(\Nt\) while
directly optimizing the original HBF objective. In Section~\ref{Sec:simulation},
we apply the two-stage approach to \eqref{P1} as a baseline.

\section{ Deep-Unfolded SSP-HBF}
\label{sec:deep_ssp}

Although the proposed SSP-HBF algorithm ensures monotonic convergence
under the safeguard mechanism, its practical convergence speed is
strongly affected by the magnitude of the shifted first-order update.
In particular, the local-curvature shift in \eqref{eq:shift} is
primarily designed to provide a stable model-based update and can
therefore be conservative when only a limited number of outer
iterations is available. Hence, although its per-iteration complexity scales linearly with $\Nt$, its overall complexity can still be high. In this section, we propose a deep-unfolded implementation
that preserves the analytical structure of SSP-HBF while leveraging data-driven training to accelerate its convergence.

\subsection{Local-Curvature-Calibrated Unfolding}

We first rewrite the conventional SSP-HBF update in
\eqref{eq:target_FD_beamformer} as
\begin{equation}
    \mathbf W_{\rm f}^{[t]}
    =
    \nabla f(\mathbf W^{[t]})
    +
    \lambda^{[t]}\mathbf W^{[t]},
\end{equation}
where $\lambda^{[t]}$ is obtained from the local quadratic coefficient
according to \eqref{eq:shift}. Since the feasible effective beamformer
has constant norm by Lemma~\ref{lem:full power}, scaling the shifted
beamformer by any \(c>0\) does not change the optimizer of
\eqref{P2:subproblem}. It also leaves the analog output of
Algorithm~\ref{alg:subproblem} unchanged and scales the digital output by
\(c\), which is then removed by the power normalization.
Hence, the SSP update can be
equivalently interpreted through the normalized shifted beamformer
\begin{equation}
    \widetilde{\mathbf W}_{\rm f}^{[t]}
    =
    \mathbf W^{[t]}
    +
    \frac{1}{\lambda^{[t]}}
    \nabla f(\mathbf W^{[t]}).
    \label{eq:ssp_normalized_target}
\end{equation}
This reveals SSP-HBF as a
model-based projected-gradient-type iteration, where
$1/\lambda^{[t]}$ determines the local update magnitude, and the hybrid
decomposition in Algorithm~\ref{alg:subproblem} approximately maps the
resulting beamformer back to the hardware-feasible HBF set.

Instead of replacing the analytically constructed local curvature, we
introduce an iteration-dependent calibration factor
$\gamma^{[t]}>0$. Motivated by \eqref{eq:ssp_normalized_target}, the
corresponding normalized update is
$\mathbf W^{[t]}+
{\gamma^{[t]}}/{\lambda^{[t]}}\nabla f(\mathbf W^{[t]})$.
Since multiplying the shifted beamformer by a positive scalar does not alter the
hybrid decomposition, we equivalently form
\begin{equation}
    \mathbf W_{{\rm f},\gamma}^{[t]}
    =
    \nabla f(\mathbf W^{[t]})
    +
    \frac{\lambda^{[t]}}{\gamma^{[t]}}
    \mathbf W^{[t]}.
    \label{eq:deep_gamma_target}
\end{equation}
Here, $\lambda^{[t]}$ continues to capture the instantaneous local
curvature of the physical ISAC objective, whereas $\gamma^{[t]}$
controls how aggressively the corresponding model-based step is taken,
i.e., $\gamma^{[t]}>1$ enlarges and $\gamma^{[t]}<1$ shrinks the step.
In particular, $\gamma^{[t]}=1$ recovers the shifted beamformer of
SSP-HBF.

\subsection{Two-Stage Inertial Acceleration}

The SSP-HBF trajectory generally exhibits two regimes, i.e., aggressive
first-order updates rapidly improve the objective in the early iterations,
whereas the later iterations exhibit a slower refinement. Accordingly, we divide the $T$ unfolded layers into two stages separated
by $T_{\rm s}$. The unfolded shifted beamformer is written uniformly as
\begin{equation}
\mathbf W_{{\rm f},{\rm DU}}^{[t]}
=
\nabla f(\mathbf W^{[t]})
+
\frac{\lambda^{[t]}}{\gamma^{[t]}}
\left[
\mathbf W^{[t]}
+
\beta^{[t]}
\left(
\mathbf W^{[t]}-\mathbf W^{[t-1]}
\right)
\right],
\label{eq:deep_two_stage_target}
\end{equation}
where $\beta^{[t]}=0$ for $t\leq T_{\rm s}$ and
$\beta^{[t]}\geq0$ for $t>T_{\rm s}$.
The update in \eqref{eq:deep_two_stage_target} is of heavy-ball type,
i.e., the gradient is evaluated at \(\mathbf W^{[t]}\) rather than at the
extrapolated point. If a candidate is rejected by the safeguard described
in Section~\ref{subsec:deep_ssp_model}, then
\(\mathbf W^{[t+1]}=\mathbf W^{[t]}\), and the inertial term vanishes at
the next layer.
During the first stage, only the local-curvature calibration
$\gamma^{[t]}$ is active, and a relatively broad admissible interval is
used to enable aggressive initial progress. During the second stage,
the admissible range of $\gamma^{[t]}$ is reduced, while the learned
inertial coefficient $\beta^{[t]}$ exploits the previous displacement
to accelerate the refinement trajectory.

Accordingly, we introduce unconstrained real-valued trainable
parameters $\xi_{\gamma}^{[t]}\in\mathbb R$ and
$\xi_{\beta}^{[t]}\in\mathbb R$, which are mapped to bounded
step-calibration and inertial coefficients through sigmoid functions.
Specifically,
\begin{equation}
\gamma^{[t]}
=
\begin{cases}
\gamma_{\min}^{(1)}
+
\left(
\gamma_{\max}^{(1)}-\gamma_{\min}^{(1)}
\right)
\operatorname{sig}\!\left(\xi_{\gamma}^{[t]}\right),
&
t\leq T_{\rm s},
\\[1mm]
\gamma_{\min}^{(2)}
+
\left(
\gamma_{\max}^{(2)}-\gamma_{\min}^{(2)}
\right)
\operatorname{sig}\!\left(\xi_{\gamma}^{[t]}\right),
&
t>T_{\rm s},
\end{cases}
\label{eq:gamma_parameterization}
\end{equation}
where $\operatorname{sig}(x)=1/(1+e^{-x})$. Similarly,
\begin{equation}
\beta^{[t]}
=
\begin{cases}
0, & t\leq T_{\rm s},\\
\beta_{\max}
\operatorname{sig}\!\left(\xi_{\beta}^{[t]}\right),
& t>T_{\rm s}.
\end{cases}
\label{eq:beta_parameterization}
\end{equation}
The trainable parameter set
\(\{\xi_{\gamma}^{[t]}\}_{t=1}^{T}\cup\{\xi_{\beta}^{[t]}\}_{t=T_{\rm s}+1}^{T}\)
thus contains only $2T-T_{\rm s}$ real scalars.

The intervals in \eqref{eq:gamma_parameterization} are selected such
that $\gamma^{[t]}=1$ is feasible in both stages.
Accordingly, $\xi_{\gamma}^{[t]}$ is initialized to yield
$\gamma^{[t]}=1$, whereas the inertial parameters are
initialized to produce a near-zero $\beta^{[t]}$. Thus, before
training, the unfolded model reproduces the uncalibrated
shifted beamformer of SSP-HBF, apart from the negligible initial inertia.

The shifted beamformer in \eqref{eq:deep_two_stage_target} is then passed to
Algorithm~\ref{alg:subproblem} warm-started from \(\mathbf E^{[t]}\), which
returns the candidate \(\mathbf E^{[t+1]}\mathbf P^{[t+1]}\). Unlike SSP-HBF,
each layer uses a fixed and small decomposition budget of \(I_{\rm AO}=5\)
alternating iterations with \(I_{\rm in}=2\) analog updates.

\begin{remark}
Unlike unfolding methods that directly learn free layer-wise step sizes~\cite{Nguyen2023DeepUnfoldingTHz,Nguyen2024UnfoldedJCASHBF,Wang2026L2ORobustHBFISAC},
Deep-SSP-HBF learns the relative calibration
\(\gamma^{[t]}\) of the curvature-based step
\(1/\lambda^{[t]}\), where \(\lambda^{[t]}\) is recomputed from the current
problem instance at every layer. It also learns a bounded inertial
coefficient \(\beta^{[t]}\), while retaining the analytical gradient,
hardware-feasible HBF decomposition, and power normalization. Thus, the
learned parameters calibrate rather than replace the model-derived update,
enabling robust generalization across objective weights, transmit
power, and system dimensions than freely learned step sizes.
\end{remark}

\subsection{Proposed Deep-SSP-HBF Model}
\label{subsec:deep_ssp_model}

Deep-SSP-HBF transforms SSP-HBF into a model-driven unfolding
network~\cite{shlezinger2023model} whose learnable parameters are the
layer-wise calibration factors $\{\gamma^{[t]}\}$ and inertial coefficients
$\{\beta^{[t]}\}$.

\subsubsection{The Proposed Unfolding DNN Framework}

\begin{figure}[t]
\center
\includegraphics[width=0.5\textwidth]{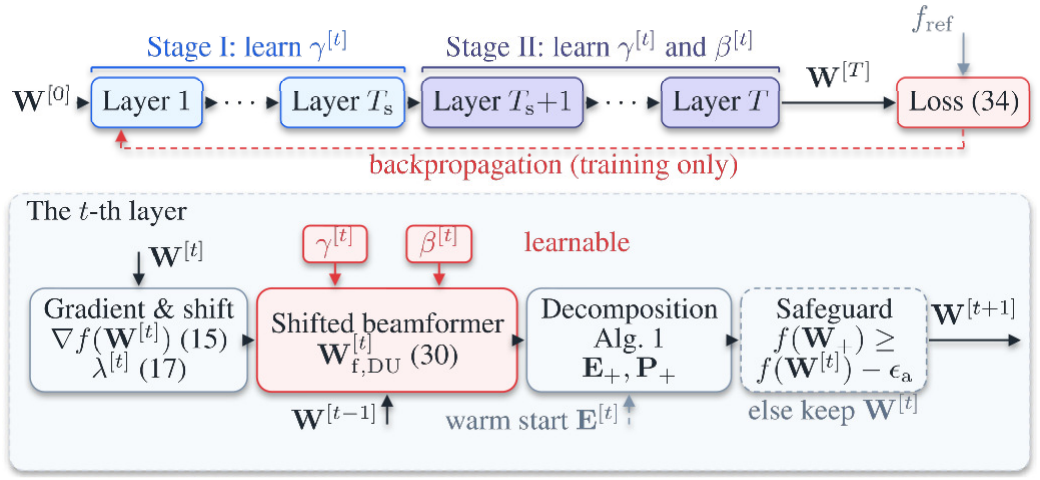}
    \vspace{-2mm}
    \caption{Architecture of Deep-SSP-HBF. Each layer retains the analytical
gradient, shift, and hybrid decomposition of SSP-HBF. Only $\gamma^{[t]}$ and $\beta^{[t]}$ (red) are learned, and the safeguard
(dashed) is active only during validation and inference.}
    \label{fig:Deep_SSP}
\end{figure}

As shown in Fig.~\ref{fig:Deep_SSP}, the SSP-HBF algorithm is unfolded into a $T$-layer network. At the
$t$-th layer, $\nabla f(\mathbf W^{[t]})$ and $\lambda^{[t]}$ are computed
from the instantaneous system parameters, the shifted beamformer
\eqref{eq:deep_two_stage_target} is formed with the learned $\gamma^{[t]}$
and $\beta^{[t]}$, and Algorithm~\ref{alg:subproblem} yields the effective
beamformer for the next layer.

During validation and inference, a candidate is accepted if
\(f(\mathbf W_{+})\ge f(\mathbf W^{[t]})-\epsilon_{\rm a}\), where
\(\epsilon_{\rm a}\ge0\) is a small numerical tolerance. Otherwise, the
current iterate is retained. Since only one candidate is tested per layer,
this safeguard requires no backtracking and allows the objective to decrease
by at most \(\epsilon_{\rm a}\) per layer, so that
\(f(\mathbf W^{[t]})\ge f(\mathbf W^{[0]})-t\epsilon_{\rm a}\). Consequently,
all layer outputs remain in
\(\{\mathbf W\in\Wset\mid f(\mathbf W)\ge f(\mathbf W^{[0]})-T\epsilon_{\rm a}\}\),
and Lemma~\ref{lem:local_smoothness} continues to hold with
\(f(\mathbf W^{[0]})\) replaced by \(f(\mathbf W^{[0]})-T\epsilon_{\rm a}\). Thus, the FIM remains uniformly nonsingular across all layers. For
\(\epsilon_{\rm a}=0\), the objective sequence is nondecreasing and bounded
above, and hence converges if further layers are appended. These guarantees
hold for any learned parameters, which therefore affect only the convergence
speed. Poorly chosen parameters may cause rejected updates and stagnation, and
the safeguard ensures stability rather than convergence to a stationary point.

\subsubsection{Model Training}

The unfolding network is trained using randomly generated channel and
sensing realizations according to the distributions described in
Section~\ref{Sec:simulation}. Let
$\mathbf W_q^{[T]}$ denote the output of the $T$-th unfolded layer for
training sample $q$, and let $f_{\rm ref}^{(q)}$ denote the
corresponding long-run SSP-HBF objective. The training goal is to
optimize the layer-wise parameters
$\{\gamma^{[t]}\}_{t=1}^{T}$ and
$\{\beta^{[t]}\}_{t=T_{\rm s}+1}^{T}$ such that the unfolded model
approaches the long-run SSP-HBF solution within a limited number of
layers.

To this end, we define the normalized terminal remaining gap as
\begin{equation}
g_q^{[T]}
=
\frac{
\left[
f_{\rm ref}^{(q)}
-
f\!\left(\mathbf W_q^{[T]}\right)
\right]_{+}
}{
\max\left\{
f_{\rm ref}^{(q)}
-
f\!\left(\mathbf W_q^{[0]}\right),
\epsilon
\right\}
},
\label{eq:deep_terminal_gap}
\end{equation}
where $\epsilon>0$ is a small constant for numerical stability.
Accordingly, the loss function is defined as
\begin{equation}
\mathrm{Loss}
=
\frac{1}{Q}
\sum_{q=1}^{Q}
g_q^{[T]}.
\label{eq:deep_training_loss}
\end{equation}
For each sample, minimizing $g_q^{[T]}$ is equivalent to maximizing
$f(\mathbf W_q^{[T]})$, since the reference and initial objectives do not
depend on the trainable parameters. The normalization only equalizes the
contributions of realizations whose objective values differ by orders of
magnitude, and it requires no ground-truth beamformers. The reference
objective is used only during offline training and is not required
during inference. During training, the safeguard is disabled, since its hard accept--reject
decision is not differentiable and a rejected layer would block the gradient
flow to its parameters. It is re-enabled for validation-based model selection
and testing, so that all reported results correspond to the safeguarded
network.

We adopt a progressive depth-extension strategy to train the unfolded model.
Specifically, a $60$-layer model is first trained, after which its depth is
extended to $T=100$, $150$, and $200$. At each extension, the learned
parameters of the existing layers are retained, the newly appended layers are
initialized with $\gamma^{[t]}=1$ and near-zero $\beta^{[t]}$, and the expanded
network is jointly fine-tuned. At each depth, the checkpoint with the smallest
validation terminal gap is kept. In our experiments, executing the first $T$ layers of the parent model
achieved a validation terminal gap comparable to that of the separately
trained $T$-layer models, so a single parent model is used for all
execution depths. The resulting $200$-layer model serves as the
parent model, and only its first $T_{\rm exe}\le200$ layers are executed during
inference, where the execution depth $T_{\rm exe}$ is selected from the
convergence results in Section~\ref{Sec:simulation}.

\section{Simulation Results}\label{Sec:simulation}

 We evaluate the convergence, computational efficiency, and system-level performance of SSP-HBF and Deep-SSP-HBF.\footnote{The source code is available online at \url{https://github.com/Nostalgia2022/Linear-Complexity-HBF-for-ISAC}.}
 \subsection{Simulation Setup}
 Unless otherwise stated, we set $N_{\rm t}=64$, $N_{\rm RF}=K=8$, $M=3$, $N_{\rm r}=80$, $L=64$, $P_{\rm t}=20$ dBm, and $\sigma_{\rm c}^2=\sigma_{\rm s}^2=0$ dBm. The nominal weight ratio is $\kappa=\delta_{\rm c}/\delta_{\rm s}=10^{-3}$, with $\delta_{\rm c}=\kappa/(1+\kappa)$ and $\delta_{\rm s}=1/(1+\kappa)$, and the user channels follow independent Rayleigh fading.

The transmit and receive arrays are half-wavelength-spaced uniform planar arrays of sizes $8\times8$ and $10\times8$, respectively, with normalized steering vectors $\mathbf a(\theta,\phi)=\mathbf a_y(\phi)\otimes\mathbf a_x(\theta,\phi)$, where $[\mathbf a_x]_n=e^{\mathrm j\pi n\sin\theta\sin\phi}/\sqrt{N_x}$ and $[\mathbf a_y]_m=e^{\mathrm j\pi m\cos\phi}/\sqrt{N_y}$ for an $N_x\times N_y$ array, and analytically evaluated angular derivatives. We consider a group-connected HBF architecture with
\begin{equation}
\mathbf Z_G=\operatorname{blkdiag}\!\left(\mathbf 1_{\frac{N_{\rm t}}G\times\frac{N_{\rm RF}}G},\ldots,\mathbf 1_{\frac{N_{\rm t}}G\times\frac{N_{\rm RF}}G}\right),
\end{equation}
and $\mathbf E=\mathbf Z_G\odot e^{\mathrm j\bm\Phi}$. We use $G\in\{1,2,4,8\}$, from fully connected ($G=1$) to sub-connected ($G=8$), with $G=4$ as the nominal setting.

The target coefficients are $\alpha_m=0.1(1+0.2\nu_{m,q})e^{\mathrm j2\pi\nu_{m,p}}$, where $\nu_{m,q},\nu_{m,p}\sim\mathcal U(0,1)$, and $\theta_m,\phi_m\sim\mathcal U(-2\pi/3,2\pi/3)$. Both methods are initialized by $\mathbf E^{[0]}=\mathbf Z_G\odot e^{\mathrm j\angle\mathbf H}$ and $\mathbf P^{[0]}=\mathbf E^{[0]\dagger}\mathbf H$, scaled to full power. For SSP-HBF, we set $\tau=2$, $I_{\rm bt}^{\max}=20$, $I_{\rm AO}=200$, and $I_{\rm in}=20$, with relative tolerances $10^{-5}$ and $10^{-4}$ for the alternating and analog beamformer updates, respectively, and the algorithm stops when the relative changes of both the SR and the CRLB are below $10^{-5}$ or after $2000$ iterations. In both methods, the shift \eqref{eq:shift} is lower-bounded by $10^{-8}$, and the acceptance tests use numerical tolerances of $10^{-10}$ (SSP-HBF) and $\epsilon_{\rm a}=10^{-8}$ (Deep-SSP-HBF). Deep-SSP-HBF uses the frozen model trained at the nominal operating point with parent depth $200$ and default execution depth $T_{\rm exe}=125$. Results are averaged over $100$ fixed test-channel realizations. All simulations are performed in MATLAB R2026a on the CSC Roihu
supercomputer with AMD EPYC~9965 processors, and all runtimes are
per-channel times measured within one single-threaded worker.

\subsection{Training Details}

For each $G$, a separate set of parameters is trained at the nominal
operating point using $500$ training and $100$ validation samples, which are
independent of the test set. We use $T_{\rm s}=10$,
$\gamma^{[t]}\in(0.25,10)$ for $t\le T_{\rm s}$, $\gamma^{[t]}\in(0.25,3)$
for $t>T_{\rm s}$, and $\beta^{[t]}\in(0,0.95)$. In both training and
inference, each unfolded layer uses the fixed inexact decomposition budget
of $I_{\rm AO}=5$ alternating iterations with $I_{\rm in}=2$ analog beamformer updates. The network is trained in
PyTorch by the Adam optimizer with a mini-batch size of $64$, for at most
$60$ epochs with a learning rate of $2\times10^{-2}$ for the initial model
and at most $50$ epochs with a learning rate of $10^{-2}$ for each depth
extension. The learning rate is halved on validation plateaus, early
stopping is based on the validation terminal gap, and gradients are clipped
to a maximum norm of $1$. Gradients are propagated through all layers,
including the truncated decompositions, while $\lambda^{[t]}$ is treated as
a constant to avoid differentiating through the eigenvalue computation in
\eqref{eq:shift}. During inference, the learned parameters are fixed, while
all model-based quantities are recomputed for each realization.

\subsection{Convergence}
\begin{figure}[t]
    \centering
    \subfigure[Convergence behavior versus the number of iterations.]{
        \includegraphics[width=0.35\textwidth]{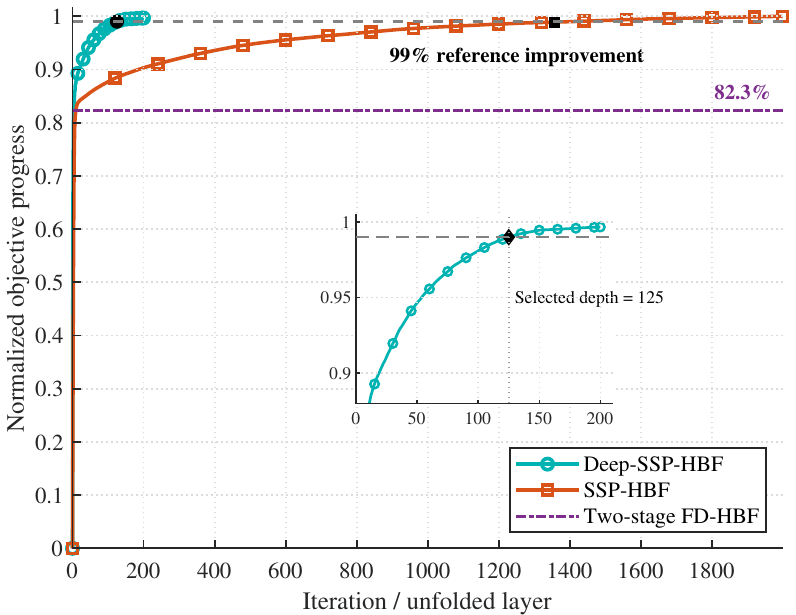}
        \label{fig:conv_iter}
    }
    \hfill
    \subfigure[Convergence behavior versus CPU time.]{
        \includegraphics[width=0.35\textwidth]{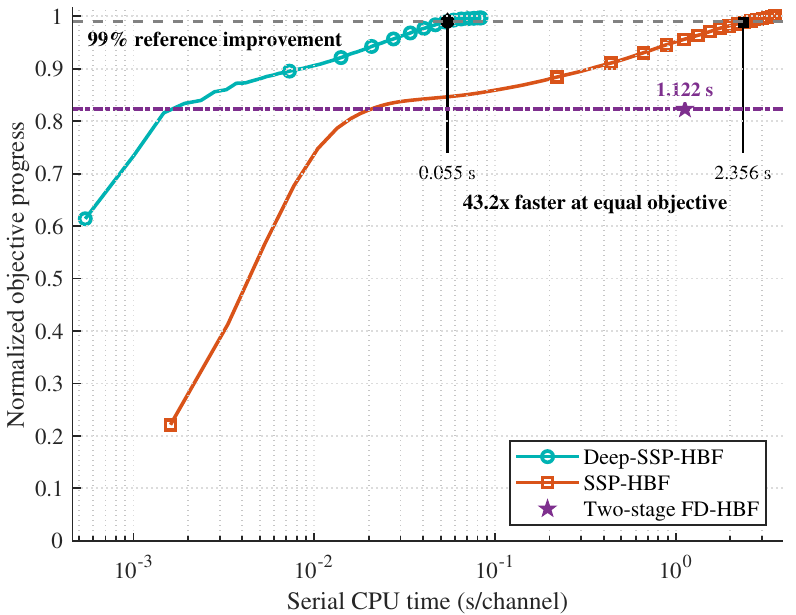}
        \label{fig:conv_time}
    }
    \caption{Convergence comparison between SSP-HBF, Deep-SSP-HBF and the two-stage FD-HBF baseline.}
    \label{fig:convergence}
\end{figure}
Fig.~\ref{fig:convergence} compares the convergence of SSP-HBF and
Deep-SSP-HBF under the nominal configuration with $G=4$, together with a
two-stage baseline~\cite{Yu2016AltMinHBF}, termed FD-HBF,
which first obtains a stationary fully digital (FD) beamformer and then
decomposes it once by Algorithm~\ref{alg:subproblem}. All methods start from the same
initialization, and the objective progress is normalized as
$\big(f-f(\mathbf W^{[0]})\big)/\big(f_{\rm ref}-f(\mathbf W^{[0]})\big)$,
where $f_{\rm ref}$ is the objective of SSP-HBF after $2000$ iterations. As
shown in Fig.~\ref{fig:conv_iter}, Deep-SSP-HBF almost achieves $99\%$ of the
reference objective improvement after $125$ unfolded layers, whereas
SSP-HBF requires $1356$ iterations on average to attain the same objective,
i.e., the number of iterations is reduced by approximately $90.8\%$. Since
each unfolded layer uses the fixed decomposition budget
$(I_{\rm AO},I_{\rm in})=(5,2)$, whereas each SSP-HBF iteration runs the full
alternating decomposition and may require backtracking, the total number of
floating-point operations (FLOPs) is reduced by approximately $98.3\%$. Only
marginal improvement is obtained after $125$ layers, and we therefore set
the practical execution depth to $T_{\rm exe}=125$ in the subsequent
experiments. In contrast, the two-stage FD-HBF baseline attains only
$82.3\%$ normalized progress, since its decomposition minimizes the distance
to the fully digital beamformer rather than the original objective.

The reductions in iterations and per-layer cost also translate into a
significant reduction in latency. As illustrated in
Fig.~\ref{fig:conv_time}, Deep-SSP-HBF completes its $125$ layers in
approximately $0.055$~seconds (s) per channel, while SSP-HBF requires
approximately $2.356$~s to attain the same objective, corresponding to an
approximately $43.2\times$ speedup. The two-stage FD-HBF baseline requires
$1.122$~s, which is dominated by the many iterations of its fully digital
stage, although the hardware constraint is ignored during the optimization.
Hence, Deep-SSP-HBF attains a higher objective than the two-stage approach
with about $20\times$ lower runtime.

\begin{figure}[t]
    \centering
    \subfigure[Per-iteration CPU time of the FIM, gradient, and shift evaluation versus the number of transmit antennas.]{
        \includegraphics[width=0.46\linewidth]{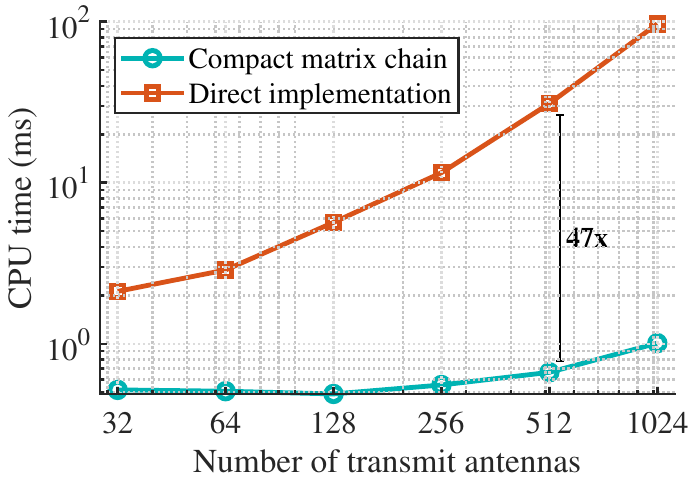}
        \label{fig:complexity_per_iteration}
    }
    \hfill
    \subfigure[FLOPs per channel at equal objective versus the number of
transmit antennas.]{
        \includegraphics[width=0.46\linewidth]{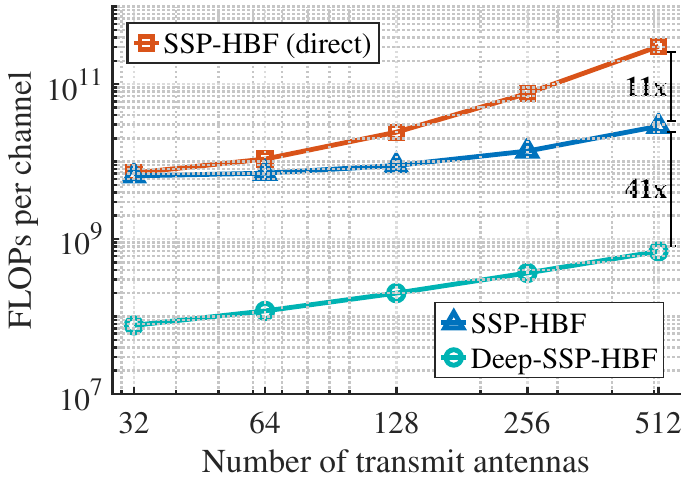}
        \label{fig:flops}
    }
    \caption{Computational efficiency of the compact matrix chain and Deep-SSP-HBF.}
    \label{fig:complexity}
\end{figure}

\begin{table}[t]\small
\centering
\caption{Comparison at the nominal operating point with the same
initialization (Deep: Deep-SSP-HBF).}
\label{tab:runtime}
\setlength{\tabcolsep}{4.5pt}
\renewcommand{\arraystretch}{1.1}
\begin{tabular}{c cc cc c}
\hline
& \multicolumn{2}{c}{Normalized objective}
& \multicolumn{2}{c}{CPU time at equal} & \\
& \multicolumn{2}{c}{progress after $125$ iter. (\%)}
& \multicolumn{2}{c}{objective (s)} & \\
\cline{2-3}\cline{4-5}
$G$ & SSP-HBF & Deep & SSP-HBF & Deep & Speedup \\
\hline
1 & 96.2 & 98.8 & 0.975 & 0.055 & $17.6\times$ \\
2 & 89.5 & 98.2 & 2.275 & 0.053 & $42.8\times$ \\
4 & 88.5 & 99.0 & 2.356 & 0.055 & $43.2\times$ \\
8 & 89.4 & 99.5 & 1.337 & 0.054 & $24.8\times$ \\
\hline
\end{tabular}
\end{table}

\subsection{Complexity and Runtime}

Fig.~\ref{fig:complexity} evaluates the computational benefit of the
compact matrix chain. The direct implementation forms the
$N_{\rm t}\times N_{\rm t}$ transmit covariance
$\mathbf R_{\mathbf x}=\mathbf W\mathbf W^{\H}$ to obtain the FIM through
$\bm\Gamma$ in \eqref{eq:gram}, evaluates the gradient in
Theorem~\ref{the:gradient} through $N_{\rm t}\times N_{\rm t}$
intermediate matrices, and obtains the shift from the dominant eigenvalue
of $\mathbf V\bm\Omega_2^{[t]}\mathbf V^{\H}$, so that its cost grows
quadratically with $N_{\rm t}$. In contrast, the compact matrix
chain computes the single product $\mathbf V^{\H}\mathbf W$, whose rows
yield the SINRs and $\bm\Psi$ in \eqref{eq:Psi}, evaluates the gradient
\eqref{eq:implicit_gradient} from right to left as in
Remark~\ref{rem:fundamental_low_dimensional_structure}, and obtains the
shift \eqref{eq:shift} from the low-dimensional matrix
$\mathbf R_{\mathbf V}\bm\Omega_2^{[t]}\mathbf R_{\mathbf V}^{\H}$. Hence, its cost grows only linearly with $N_{\rm t}$, as shown in
Section~\ref{sec:complexity}. Accordingly, the CPU time of the direct
implementation in Fig.~\ref{fig:complexity_per_iteration} grows rapidly
with $N_{\rm t}$, whereas that of the compact matrix chain increases only
mildly, resulting in an approximately $47\times$ reduction for
$N_{\rm t}=512$.

Fig.~\ref{fig:flops} compares the FLOPs per channel that each method
requires to attain the objective of Deep-SSP-HBF with $T_{\rm exe}=125$,
which corresponds to a normalized objective progress of $97.7$--$99.8\%$
for $N_{\rm t}=32$--$512$. Here, the direct implementation follows the
same SSP-HBF iterates and additionally obtains the shift by power
iteration on the $N_{\rm t}\times N_{\rm t}$ matrix
$\mathbf V\bm\Omega_2^{[t]}\mathbf V^{\H}$. Its FLOPs grow approximately
quadratically with $N_{\rm t}$, whereas both methods based on the compact
matrix chain scale approximately linearly. Unlike
Fig.~\ref{fig:complexity_per_iteration}, which isolates the evaluation of
the FIM, gradient, and shift, Fig.~\ref{fig:flops} also includes the hybrid
decomposition, which is common to both implementations. Hence, the
compact matrix chain reduces the total FLOPs of SSP-HBF by about
$11\times$ for $N_{\rm t}=512$, and Deep-SSP-HBF further reduces them by
$37\times$--$85\times$ owing to its fewer iterations and the fixed inexact
decomposition in each layer. Overall, Deep-SSP-HBF requires only about $0.2\%$ of the FLOPs of SSP-HBF
with the direct implementation for $N_{\rm t}=512$, and the gap widens with
the array size.

Table~\ref{tab:runtime} compares both methods at the nominal operating
point. After $T_{\rm exe}=125$ layers, Deep-SSP-HBF achieves a
normalized objective progress of $98.2$--$99.5\%$, whereas SSP-HBF
truncated after the same $125$ iterations achieves only $88.5$--$96.2\%$.
To attain the objective of Deep-SSP-HBF, SSP-HBF requires on average
$328$--$1612$ iterations and $0.98$--$2.36$~s per channel, compared with
$0.053$--$0.055$~s for Deep-SSP-HBF, i.e., speedups of
$17.6\times$--$43.2\times$ at equal objective. The runtime of Deep-SSP-HBF
is nearly independent of $G$, since its depth and per-layer decomposition
budget are fixed. The speedup is smallest for $G=1$, for which SSP-HBF
itself converges fastest, and largest for $G=2$ and $4$.

\begin{figure}[t]
    \centering
    \includegraphics[width=0.35\textwidth]{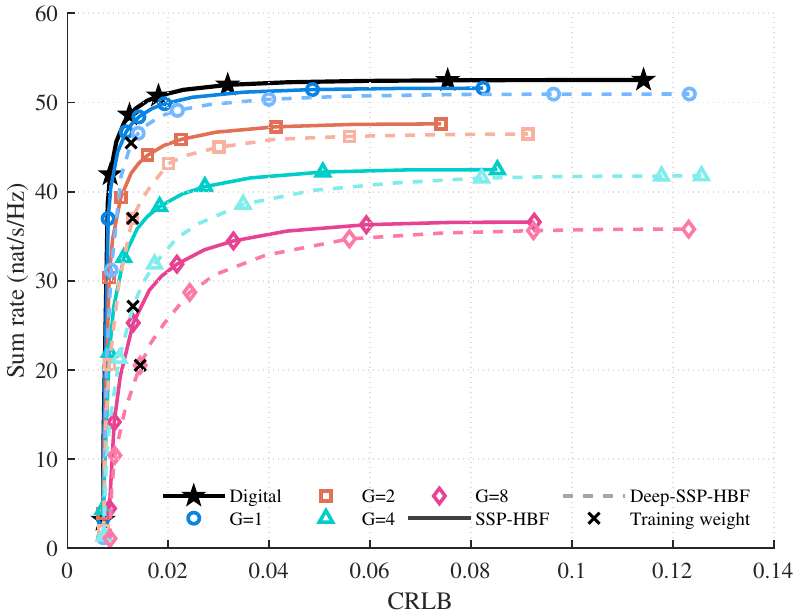}
    \vspace{-2mm}
    \caption{Communications--sensing tradeoff achieved by fully digital beamforming, SSP-HBF, and Deep-SSP-HBF under different hybrid connectivity levels.}
    \label{fig:tradeoff}
\end{figure}

\subsection{Communications and Sensing Performance}

 Fig.~\ref{fig:tradeoff} compares the communications--sensing tradeoff achieved by fully digital beamforming, SSP-HBF, and the proposed Deep-SSP-HBF with the practical execution depth $T_{\rm exe}=125$. In the fully digital case, the hybrid decomposition is not needed, since,
for the power constraint alone, \eqref{P2:subproblem} admits the
closed-form solution
$\mathbf W=\sqrt{P_{\rm t}}\,\mathbf W_{\rm f}^{[t]}/\|\mathbf W_{\rm f}^{[t]}\|_{\rm F}$,
so that SSP-HBF reduces to a fully digital SSP iteration. Among the hybrid architectures, the achievable tradeoff region gradually shrinks as $G$ increases from $1$ to $8$, reflecting the increasing restriction imposed by the analog connectivity. In particular, the fully connected architecture ($G=1$) most closely approaches the fully digital benchmark, whereas the sub-connected architecture ($G=8$) exhibits the largest loss. More importantly, the dashed Deep-SSP-HBF curves closely follow their solid SSP-HBF counterparts across the entire tradeoff region, with an almost negligible gap for $G=1$ and a small residual loss for $G=2$, $4$, and $8$. Recall that the Deep-SSP-HBF models are trained only at the nominal tradeoff weight, indicated by the crosses, and are directly applied to all other operating points without retraining. Note that SSP-HBF in Fig.~\ref{fig:tradeoff} is warm-started from the
solution at the neighboring weight, whereas Deep-SSP-HBF is cold-started
at every weight, so the residual gap also reflects the initialization. Therefore, the learned finite-depth acceleration generalizes well across communications--sensing preferences rather than being specialized to a single training weight.

\begin{figure}[t]
    \centering
    \subfigure[Performance versus the number of users.]{
        \includegraphics[width=0.35\textwidth]{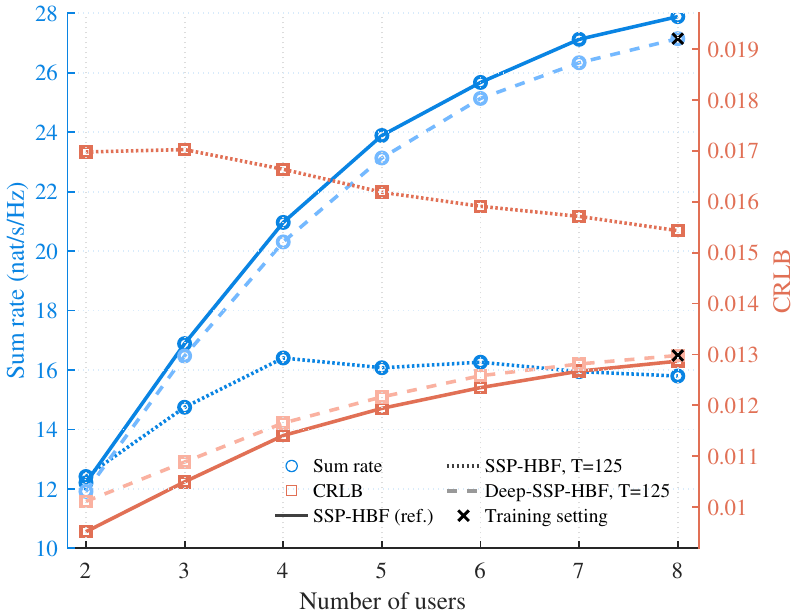}
        \label{fig:generalization_K}
    }
    \hfill
    \subfigure[Performance versus the number of sensing targets.]{
        \includegraphics[width=0.35\textwidth]{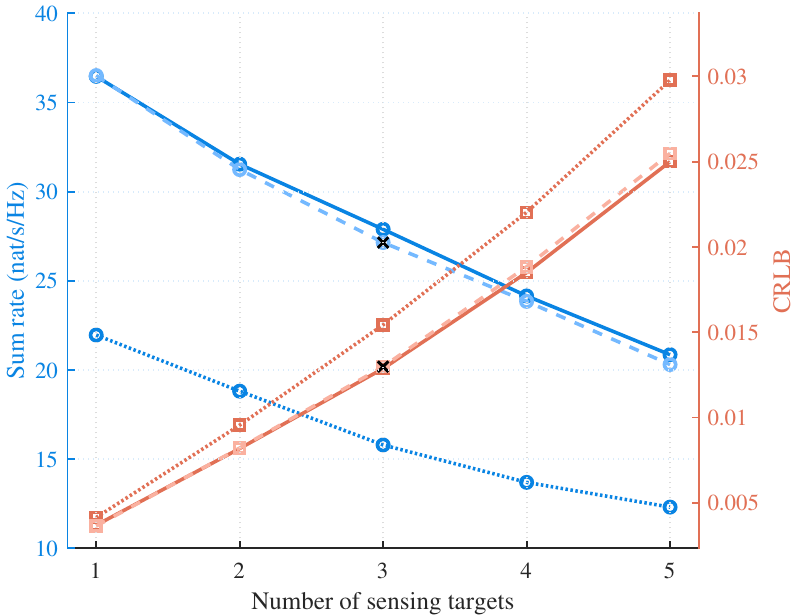}
        \label{fig:generalization_M}
    }
    \caption{Generalization performance of Deep-SSP-HBF under different numbers of users and sensing targets.}
    \label{fig:generalization_KM}
\end{figure}

Fig.~\ref{fig:generalization_KM} evaluates dimension generalization. With $T_{\rm exe}=125$, Deep-SSP-HBF closely follows the long-run SSP-HBF reference in both SR and CRLB as either the number of users or targets varies, although the model is used without retraining. This indicates that recomputing the model-based quantities online allows the learned scalar acceleration parameters to transfer across different communications and sensing dimensions. In contrast, SSP-HBF truncated after the same $125$ iterations remains far from the long-run solution, confirming that the acceleration stems from the learned calibration and inertia rather than from the iteration budget itself.

\begin{figure}[t]
    \centering
    \subfigure[Performance versus transmit power.]{
        \includegraphics[width=0.35\textwidth]{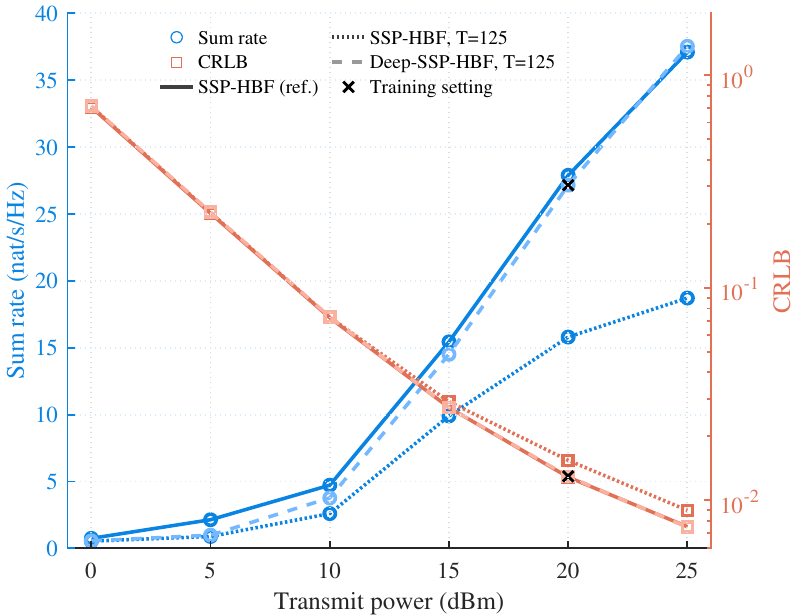}
        \label{fig:generalization_Pt}
    }
    \hfill
    \subfigure[Performance versus the number of transmit antennas.]{
        \includegraphics[width=0.35\textwidth]{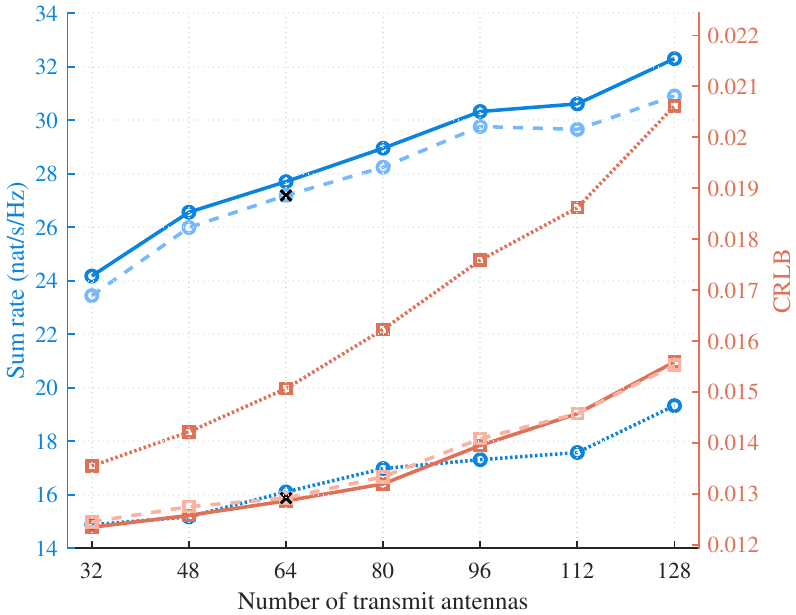}
        \label{fig:generalization_Nt}
    }
    \caption{Generalization performance of Deep-SSP-HBF under different transmit powers and numbers of transmit antennas.}
    \label{fig:generalization_PtNt}
\end{figure}

Fig.~\ref{fig:generalization_PtNt} shows the performance of the compared schemes under different transmit-power and array-size mismatches between the training and evaluation phases. Although training uses only $P_{\rm t}=20$ dBm and $N_{\rm t}=64$, Deep-SSP-HBF remains close to long-run SSP-HBF over the range $P_{\rm t}=0$--$25$ dBm and for both smaller and larger arrays. The SR generally increases with $N_{\rm t}$, whereas the CRLB need not decrease monotonically because the optimized weighted objective can allocate the additional spatial degrees of freedom differently between communications and sensing. Moreover, with normalized steering vectors, the echo power does not benefit from the transmit array gain, whereas the gain of the Rayleigh user channels grows with $N_{\rm t}$, which further tilts the weighted tradeoff toward communications.

\section{Conclusion}
\label{Sec:conclusion}
We have investigated HBF for the direct balancing of the multi-user SR and
the multi-target CRLB in MIMO ISAC under general fixed-connectivity analog
architectures. Exploiting the compact computational structure of the objective, the proposed matrix-chain implementation evaluates the sensing FIM and gradient without forming large transmit-domain matrices. SSP-HBF then combines a local-curvature-based shifted beamformer with
structured HBF approximation, where the shift is obtained from a
low-dimensional eigenvalue problem and the shifted beamformer is projected onto
the hardware-feasible set by a warm-started alternating decomposition. Its
safeguarded iteration is guaranteed to keep the FIM uniformly nonsingular,
to terminate each backtracking search after finitely many steps, and to
converge monotonically. Deep-SSP-HBF then unfolds SSP-HBF and learns only a
few bounded layer-wise acceleration parameters, namely a calibration factor
and a second-stage inertial coefficient, which also compensate for the
fixed inexact decomposition used in each layer, so that both the number of
iterations and the per-iteration cost are reduced. Numerical results show increasing computational savings with array size and substantial finite-iteration acceleration. With $T_{\rm exe}=125$, Deep-SSP-HBF closely tracks long-run SSP-HBF across connectivity levels and tradeoff weights, and the same frozen model generalizes to different numbers of users and targets, transmit powers, and array sizes.

\appendix
\section{Appendix}
\numberwithin{lemma}{subsection} 
\numberwithin{corollary}{subsection} 
\numberwithin{remark}{subsection} 
\numberwithin{equation}{subsection}	

\subsection{Derivation of the FIM}
\label{App:derivation of FIM}
Here, we provide the detailed derivations of the submatrices $\{\mathbf F_{ij}\}$ of the FIM in \eqref{eq:CRLB}. For the parameter vector \(\bm\omega\) defined in Section~\ref{System model} and the complex Gaussian observation model, the $(i,j)$-th FIM
subblock associated with
$\bm\omega_i,\bm\omega_j\in
\{\bm\theta,\bm\phi,\Re\{\bm\alpha\},\Im\{\bm\alpha\}\}$
is given by \cite{bekkerman2006target}
\begin{equation}
\mathbf F_{\bm\omega_i\bm\omega_j}
=
\frac{2}{\sigma_\rms^2}
\Re\left\{
\sum_{l=1}^{L}
\frac{\partial\mathbf v_\rms^{\H}[l]}
{\partial\bm\omega_i}
\frac{\partial\mathbf v_\rms[l]}
{\partial\bm\omega_j}
\right\},
\label{eq:fim_block_definition_appendix}
\end{equation}
where
$\mathbf v_\rms[l]=\mathbf y_\rms[l]-\mathbf n_\rms[l]$
denotes the noiseless echo signal, and
\(\mathbf R_{\mathbf x}=\mathbf E\mathbf P\mathbf P^{\H}\mathbf E^{\H}=\mathbf W\mathbf W^{\H}\).

Let $\mathbf e_i$ denote the $i$-th column of $\mathbf I_M$.
Using the derivative steering matrices in
\eqref{eq:steering_derivatives}, the required partial derivatives are
\begin{align}
\frac{\partial\mathbf v_\rms[l]}{\partial\theta_i}
&=
\dot{\mathbf B}_{\bm\theta}\mathbf e_i\mathbf e_i^{\T}
\bm\Upsilon\mathbf A^{\H}\mathbf x[l]
+
\mathbf B\mathbf e_i\mathbf e_i^{\T}
\bm\Upsilon\dot{\mathbf A}_{\bm\theta}^{\H}\mathbf x[l],
\nonumber\\
\frac{\partial\mathbf v_\rms[l]}{\partial\phi_i}
&=
\dot{\mathbf B}_{\bm\phi}\mathbf e_i\mathbf e_i^{\T}
\bm\Upsilon\mathbf A^{\H}\mathbf x[l]
+
\mathbf B\mathbf e_i\mathbf e_i^{\T}
\bm\Upsilon\dot{\mathbf A}_{\bm\phi}^{\H}\mathbf x[l],
\nonumber\\
\frac{\partial\mathbf v_\rms[l]}
{\partial\Re\{\alpha_i\}}
&=
\mathbf B\mathbf e_i\mathbf e_i^{\T}
\mathbf A^{\H}\mathbf x[l],
\nonumber\\
\frac{\partial\mathbf v_\rms[l]}
{\partial\Im\{\alpha_i\}}
&=
\mathrm j
\mathbf B\mathbf e_i\mathbf e_i^{\T}
\mathbf A^{\H}\mathbf x[l].
\label{eq:fim_partials_appendix}
\end{align}
Let \(\mathbf a_i\), \(\dot{\mathbf a}_{\theta,i}\), \(\dot{\mathbf a}_{\phi,i}\),
\(\mathbf b_i\), \(\dot{\mathbf b}_{\theta,i}\), and \(\dot{\mathbf b}_{\phi,i}\)
denote the \(i\)-th columns of \(\mathbf A\), \(\dot{\mathbf A}_{\bm\theta}\),
\(\dot{\mathbf A}_{\bm\phi}\), \(\mathbf B\), \(\dot{\mathbf B}_{\bm\theta}\), and
\(\dot{\mathbf B}_{\bm\phi}\), respectively. As a representative example,
substituting the derivatives with respect to \(\theta_i\) and \(\phi_j\) in
\eqref{eq:fim_partials_appendix} into
\eqref{eq:fim_block_definition_appendix} and using
\(\sum_{l=1}^{L}\mathbf x[l]\mathbf x^{\H}[l]=L\mathbf R_{\mathbf x}\) yields
\(\mathbf F_{\bm\theta\bm\phi}=\frac{2L}{\sigma_\rms^2}\Re\{\mathbf F_{12}\}\),
where
\begin{align}
[\mathbf F_{12}]_{ij}
={}&\alpha_i^{*}\alpha_j\big(
 \mathbf a_j^\H\mathbf R_{\mathbf x}\mathbf a_i\,
 \dot{\mathbf b}_{\theta,i}^\H\dot{\mathbf b}_{\phi,j}
+\dot{\mathbf a}_{\phi,j}^\H\mathbf R_{\mathbf x}\mathbf a_i\,
 \dot{\mathbf b}_{\theta,i}^\H\mathbf b_j
\nonumber\\
&+\mathbf a_j^\H\mathbf R_{\mathbf x}\dot{\mathbf a}_{\theta,i}\,
 \mathbf b_i^\H\dot{\mathbf b}_{\phi,j}
+\dot{\mathbf a}_{\phi,j}^\H\mathbf R_{\mathbf x}\dot{\mathbf a}_{\theta,i}\,
 \mathbf b_i^\H\mathbf b_j\big).
\label{eq:F12_entry}
\end{align}
In terms of the blocks of \(\bm\Gamma\) and \(\bm\Xi\) in \eqref{eq:gram},
the four terms in \eqref{eq:F12_entry} are the \((i,j)\)-th entries of
\(\bm\Upsilon^{*}(\bm\Gamma_{00}^{\T}\odot\bm\Xi_{\bm\theta\bm\phi})\bm\Upsilon\),
\(\bm\Upsilon^{*}(\bm\Gamma_{\bm\phi0}^{\T}\odot\bm\Xi_{\bm\theta0})\bm\Upsilon\),
\(\bm\Upsilon^{*}(\bm\Gamma_{0\bm\theta}^{\T}\odot\bm\Xi_{0\bm\phi})\bm\Upsilon\), and
\(\bm\Upsilon^{*}(\bm\Gamma_{\bm\phi\bm\theta}^{\T}\odot\bm\Xi_{00})\bm\Upsilon\),
respectively, where we used
\((\mathbf D_1\mathbf X\mathbf D_2)\odot\mathbf C=\mathbf D_1(\mathbf X\odot\mathbf C)\mathbf D_2\)
for diagonal \(\mathbf D_1\) and \(\mathbf D_2\). Proceeding analogously for
the remaining pairs of parameters gives the FIM in \eqref{eq:CRLB} with
\begin{align}
    \mathbf F_{pq}={}&\bm\Upsilon^{*}\big(
      \bm\Gamma_{00}^{\T}\odot\bm\Xi_{pq}
     +\bm\Gamma_{0 p}^{\T}\odot\bm\Xi_{0 q}
     \nonumber\\
     &+\bm\Gamma_{q0}^{\T}\odot\bm\Xi_{p0}
     +\bm\Gamma_{qp}^{\T}\odot\bm\Xi_{00}\big)\bm\Upsilon,
     \nonumber\\
    \mathbf F_{p3}={}&\bm\Upsilon^{*}\big(
      \bm\Gamma_{00}^{\T}\odot\bm\Xi_{p0}
     +\bm\Gamma_{0 p}^{\T}\odot\bm\Xi_{00}\big),
     \nonumber\\
    \mathbf F_{33}={}&\bm\Gamma_{00}^{\T}\odot\bm\Xi_{00},
    \label{FIM:blocks}
\end{align}
for \(p,q\in\{\bm\theta,\bm\phi\}\), where \(\mathbf F_{11}=\mathbf F_{\bm\theta\bm\theta}\),
\(\mathbf F_{12}=\mathbf F_{\bm\theta\bm\phi}\), \(\mathbf F_{22}=\mathbf F_{\bm\phi\bm\phi}\),
\(\mathbf F_{13}=\mathbf F_{\bm\theta3}\), and \(\mathbf F_{23}=\mathbf F_{\bm\phi3}\).
The four terms in \(\mathbf F_{pq}\) follow from the product rule, since the
derivative with respect to each angle acts either on the transmit steering
vector (through \(\bm\Gamma\)) or on the receive steering vector (through
\(\bm\Xi\)). In \(\mathbf F_{p3}\) and \(\mathbf F_{33}\), only the angular
parameters induce such derivatives. Since the hybrid architecture affects the echo model only through $\mathbf R_{\mathbf x}=\mathbf W\mathbf W^{\H}$, these blocks coincide with those of the fully digital model, whose detailed entry-wise expressions can be found in \cite{Fang2026OptimalISAC}.

\subsection{Proof of Lemma~\ref{lem:full power}}
\label{app:full power}
Suppose that a locally optimal solution
\((\mathbf E^\star,\mathbf P^\star,\mathbf W^\star)\) satisfies
\(\|\mathbf W^\star\|_{\rm F}^{2}<P_{\rm t}\). Since the objective is finite
at a local optimum, \(\mathbf F(\mathbf W^\star)\succ\mathbf 0\). Define
\(\bar{\mathbf W}=\mathbf E^\star(\vartheta\mathbf P^\star)=\vartheta\mathbf W^\star\)
with \(1<\vartheta\le\sqrt{P_{\rm t}}/\|\mathbf W^\star\|_{\rm F}\).
As the analog beamformer remains unchanged, \(\mathbf E^\star\) continues
to satisfy the fixed-structure analog constraint, while
\(\|\bar{\mathbf W}\|_{\rm F}^{2}\leq P_{\rm t}\).

For user \(k\), scaling the effective beamformer by \(\vartheta\) yields
\[
    \operatorname{SINR}_k(\bar{\mathbf W})
    =
    \frac{\vartheta^2|\mathbf h_k^{\H}\mathbf w_k^\star|^2}
    {\vartheta^2\sum_{j\neq k}
    |\mathbf h_k^{\H}\mathbf w_j^\star|^2
    +\sigma_{{\rm c}k}^{2}}
    >
    \operatorname{SINR}_k(\mathbf W^\star),
\]
provided that the desired signal power is nonzero. Hence, the communications
SR does not decrease and is strictly increased for any user with a
nonzero desired signal.

Moreover, because the FIM is linear in the transmit covariance
\(\mathbf R_{\mathbf x}=\mathbf W\mathbf W^{\H}\), we have
\(\mathbf F(\bar{\mathbf W})=\vartheta^2\mathbf F(\mathbf W^\star)\), and hence
\[
    -\operatorname{tr}\!\left(
    \mathbf F^{-1}(\bar{\mathbf W})
    \right)
    =
    -\vartheta^{-2}
    \operatorname{tr}\!\left(
    \mathbf F^{-1}(\mathbf W^\star)
    \right)
    >
    -\operatorname{tr}\!\left(
    \mathbf F^{-1}(\mathbf W^\star)
    \right).
\]
Therefore, increasing the digital-beamformer
amplitude produces a feasible
point with a strictly larger objective value, contradicting the local
optimality of
\((\mathbf E^\star,\mathbf P^\star,\mathbf W^\star)\).
Hence, every locally optimal solution must satisfy
\(\|\mathbf W^\star\|_{\rm F}^{2}=P_{\rm t}\).

The two scaling facts above also yield a property used in Appendix~\ref{app:projection}.
For any \(\mathbf W\) with \(\mathbf F(\mathbf W)\succ\mathbf 0\), let
\(g(\vartheta)\triangleq f(\vartheta\mathbf W)\). By the chain rule,
\(g'(1)=\langle\nabla f(\mathbf W),\mathbf W\rangle\). Since
\(\operatorname{SINR}_k(\vartheta\mathbf W)\) is nondecreasing in \(\vartheta\),
\(\frac{\mathrm d}{\mathrm d\vartheta}\delta_{\rm c}\sum_kR_k(\vartheta\mathbf W)\big|_{\vartheta=1}\ge0\).
Moreover, \(\mathbf F(\vartheta\mathbf W)=\vartheta^2\mathbf F(\mathbf W)\) gives
\(-\delta_{\rm s}\operatorname{tr}(\mathbf F^{-1}(\vartheta\mathbf W))
=-\delta_{\rm s}\vartheta^{-2}\operatorname{tr}(\mathbf F^{-1}(\mathbf W))\),
whose derivative at \(\vartheta=1\) is \(2\delta_{\rm s}\operatorname{tr}(\mathbf F^{-1}(\mathbf W))\).
Hence,
\begin{equation}
    \left\langle\nabla f(\mathbf W),\mathbf W\right\rangle
    \ge
    2\delta_{\rm s}\operatorname{tr}\!\left(\mathbf F^{-1}(\mathbf W)\right)
    >0.
    \label{eq:radial_derivative}
\end{equation}

\subsection{Proof of Theorem~\ref{the:gradient}}
\label{app:gradient}

We derive the communications and sensing gradients separately.
For user $k$, define
\begin{equation*}
S_k\triangleq|\eh_k^\H\mathbf w_k|^2,\quad
I_k\triangleq\sum_{j\neq k}|\eh_k^\H\mathbf w_j|^2+\sigma_{\rmc k}^2 .
\end{equation*}
Since $R_k=\log(S_k+I_k)-\log I_k$, straightforward differentiation gives
\begin{equation}
\nabla_{\mathbf w_k} f_{\rmc}(\mathbf W)
=
2\delta_{\rmc}\eh_k\chi_k
-
2\delta_{\rmc}
\sum_{i=1}^{K}
\zeta_i\eh_i\eh_i^\H\mathbf w_k,
\end{equation}
where $\chi_k\triangleq
\frac{\eh_k^\H\mathbf w_k}{I_k} $ and $
\zeta_k\triangleq
\frac{S_k}{I_k(S_k+I_k)}.$

Collecting the gradients for all users yields
\begin{equation}
\nabla_{\mathbf W} f_{\rmc}(\mathbf W)
=
2\delta_{\rmc}\eH\bm\Sigma_1
-
2\delta_{\rmc}\eH\bm\Sigma_2\eH^\H\mathbf W,
\label{gradient of fc}
\end{equation}
where
$\eH=[\eh_1,\ldots,\eh_K]$,
$\bm\Sigma_1=\operatorname{diag}(\chi_1,\ldots,\chi_K)$, and
$\bm\Sigma_2=\operatorname{diag}(\zeta_1,\ldots,\zeta_K)$.

For the sensing component, let
$\bar f_{\rms}(\mathbf W)\triangleq-\operatorname{tr}(\mathbf F^{-1})$,
so that $f_{\rms}=\delta_{\rms}\bar f_{\rms}$. Its differential is $\mathrm d \bar f_{\rms}(\mathbf W)
=
\operatorname{tr}
\left(
\mathbf F^{-2}\mathrm d\mathbf F
\right).$
Write $\mathbf F=\frac{2L}{\sigma_\rms^2}\bar{\mathbf F}$, where
$\bar{\mathbf F}$ is the $4\times4$ block matrix in \eqref{eq:CRLB}, and let
$\bm\Pi\triangleq\frac{2L}{\sigma_\rms^2}\mathbf F^{-2}$, partitioned
conformally into $M\times M$ real blocks $\bm\Pi_{ab}$,
$a,b\in\{1,\ldots,4\}$. Since $\bar{\mathbf F}$ and $\bm\Pi$ are
symmetric, pairing the $(a,b)$ and $(b,a)$ blocks gives
\begin{equation}
\operatorname{tr}\left(\mathbf F^{-2}\mathrm d\mathbf F\right)
=
\sum_{a\le b}\varpi_{ab}
\operatorname{tr}\left(\bm\Pi_{ba}\,\mathrm d\bar{\mathbf F}_{ab}\right),
\end{equation}
with $\varpi_{aa}=1$ and $\varpi_{ab}=2$ for $a<b$. By \eqref{eq:CRLB},
each upper block satisfies $\bar{\mathbf F}_{ab}=\Re\{\widetilde{\mathbf F}_{ab}\}$
or $\bar{\mathbf F}_{ab}=-\Im\{\widetilde{\mathbf F}_{ab}\}=\Re\{\mathrm j\widetilde{\mathbf F}_{ab}\}$
for some $\widetilde{\mathbf F}_{ab}\in\{\mathbf F_{11},\mathbf F_{12},\mathbf F_{13},\mathbf F_{22},\mathbf F_{23},\mathbf F_{33}\}$.
We set $c_{ab}=1$ in the former case and $c_{ab}=\mathrm j$
in the latter. Since $\bm\Pi_{ba}$ is real,
$\operatorname{tr}(\bm\Pi_{ba}\mathrm d\bar{\mathbf F}_{ab})
=\Re\{\operatorname{tr}(c_{ab}\bm\Pi_{ba}\mathrm d\widetilde{\mathbf F}_{ab})\}$.
By \eqref{FIM:blocks}, each \(\widetilde{\mathbf F}_{ab}\) takes the form
\begin{equation}
\widetilde{\mathbf F}_{ab}
=
\mathbf D_a^{*}
\Big(\sum_{(u,v,\mathbf C)\in\mathcal T_{ab}}\bm\Gamma_{uv}^{\T}\odot\mathbf C\Big)
\mathbf D_b,
\label{eq:Ftilde_generic}
\end{equation}
where \(\mathbf D_1=\mathbf D_2=\bm\Upsilon\), \(\mathbf D_3=\mathbf D_4=\mathbf I_M\),
and \(\mathcal T_{ab}\) collects the index pairs \((u,v)\) together with the
corresponding blocks \(\mathbf C\) of \(\bm\Xi\) in \eqref{FIM:blocks}, e.g.,
\(\mathcal T_{13}=\{(0,0,\bm\Xi_{\bm\theta0}),
(0,\bm\theta,\bm\Xi_{00})\}\). Let
\(\mathbf J_0,\mathbf J_\bmth,\mathbf J_\bmph\in\{0,1\}^{3M\times M}\) be the
block selectors satisfying \(\bm\Gamma_{uv}=\mathbf J_u^\T\bm\Gamma\mathbf J_v\).
For any \(M\times M\) matrices \(\mathbf Y\), \(\mathbf X\), and \(\mathbf C\)
and diagonal \(\mathbf D\) and \(\mathbf D'\), it holds that
\begin{equation}
\operatorname{tr}\big(\mathbf Y\mathbf D^{*}(\mathbf X^{\T}\odot\mathbf C)\mathbf D'\big)
=
\operatorname{tr}\big(\mathbf X\big((\mathbf D^{*}\mathbf Y^{\T}\mathbf D')\odot\mathbf C\big)\big).
\label{eq:trace_hadamard}
\end{equation}
Applying \eqref{eq:trace_hadamard} with \(\mathbf Y=c_{ab}\bm\Pi_{ba}\)
and \(\bm\Pi_{ba}^\T=\bm\Pi_{ab}\), together with
\(\mathrm d\bm\Gamma_{uv}=\mathbf J_u^\T\mathrm d\bm\Gamma\mathbf J_v\), yields
\begin{equation}
\mathrm d\bar f_{\rms}(\mathbf W)
=
\Re\big\{\operatorname{tr}\big(\mathrm d\bm\Gamma\,\widetilde{\bm\Sigma}_3\big)\big\},
\label{eq:sensing_diff_Gamma}
\end{equation}
where
\begin{equation}
\widetilde{\bm\Sigma}_3
\triangleq
\sum_{a\le b}\varpi_{ab}c_{ab}\!\!
\sum_{(u,v,\mathbf C)\in\mathcal T_{ab}}\!\!
\mathbf J_v\big((\mathbf D_a^{*}\bm\Pi_{ab}\mathbf D_b)\odot\mathbf C\big)\mathbf J_u^{\T}
\label{eq:Sigma3_explicit}
\end{equation}
is a \(3M\times3M\) matrix. Since
\(\mathrm d\bm\Gamma=\bar{\mathbf A}^\H\mathrm d\mathbf R_{\mathbf x}\bar{\mathbf A}\)
by \eqref{eq:gram} and \(\mathrm d\mathbf R_{\mathbf x}\) is Hermitian,
\eqref{eq:sensing_diff_Gamma} becomes
\(\mathrm d\bar f_{\rms}(\mathbf W)=\operatorname{tr}(\mathrm d\mathbf R_{\mathbf x}\mathbf Q)\),
where
\begin{equation}
\mathbf Q
\triangleq
\bar{\mathbf A}\bm\Sigma_3\bar{\mathbf A}^{\H},
\qquad
\bm\Sigma_3\triangleq\frac{\widetilde{\bm\Sigma}_3+\widetilde{\bm\Sigma}_3^\H}{2}.
\label{eq:Q_compact}
\end{equation}
Finally, using
\(\mathrm d\mathbf R_{\mathbf x}=\mathrm d\mathbf W\mathbf W^\H+\mathbf W\mathrm d\mathbf W^\H\)
and \(\mathbf Q=\mathbf Q^\H\), we obtain
\(\mathrm d\bar f_{\rms}(\mathbf W)=\Re\{\operatorname{tr}[(2\mathbf Q\mathbf W)^\H\mathrm d\mathbf W]\}\),
and hence
\begin{equation}
\nabla_{\mathbf W}f_{\rms}(\mathbf W)
=
2\delta_{\rms}\bar{\mathbf A}\bm\Sigma_3\bar{\mathbf A}^\H\mathbf W.
\label{gradient of fs}
\end{equation}

Combining \eqref{gradient of fc} and \eqref{gradient of fs} with
\(\mathbf V=[\mathbf H,\bar{\mathbf A}]\) gives
\(\nabla_{\mathbf W} f(\mathbf W)=\mathbf V\bm\Omega_1+\mathbf V\bm\Omega_2\mathbf V^\H\mathbf W\)
with \(\bm\Omega_1\) and \(\bm\Omega_2\) in \eqref{eq:omega12},
which proves Theorem~\ref{the:gradient}.

\subsection{Proof of Lemma~\ref{lem:local_smoothness}}
\label{app:local_smoothness}

\emph{(a)} Increasing the interference does not increase \(R_k\), and
\(|\mathbf h_k^\H\mathbf w_k|^2\le\|\mathbf h_k\|^2\|\mathbf w_k\|^2\le
P_{\rm t}\|\mathbf h_k\|^2\) on \(\Wset\). Hence,
\(\sum_kR_k\le\bar R\) on \(\Wset\). For \(\mathbf W\in\Sset\),
\begin{align*}
    \delta_{\rm s}\operatorname{tr}\!\left(\mathbf F^{-1}(\mathbf W)\right)
    &=\delta_{\rm c}\sum_kR_k(\mathbf W)-f(\mathbf W)\\
    &\le\delta_{\rm c}\bar R-f(\mathbf W^{[0]})\triangleq D_0,
\end{align*}
where \(D_0>0\) because
\(f(\mathbf W^{[0]})<\delta_{\rm c}\sum_kR_k(\mathbf W^{[0]})\le\delta_{\rm c}\bar R\).
Since \(\operatorname{tr}(\mathbf F^{-1})\ge1/\lambda_{\min}(\mathbf F)\),
we obtain \(\lambda_{\min}(\mathbf F(\mathbf W))\ge\delta_{\rm s}/D_0=\mu_0\).

\emph{(b)} By \eqref{eq:CRLB} and \eqref{FIM:blocks}, the FIM depends on
\(\mathbf W\) only through \(\mathbf R_{\mathbf x}=\mathbf W\mathbf W^\H\),
via a linear map \(\mathcal L\), i.e.,
\(\mathbf F(\mathbf W)=\mathcal L(\mathbf W\mathbf W^\H)\). Let
\(c_{\rm F}\triangleq\sup_{\|\mathbf X\|_{\rm F}=1}\|\mathcal L(\mathbf X)\|_2<\infty\).
For \(\mathbf W'\in\Sset\) and \(\mathbf W=\mathbf W'+\bm\Delta\) with
\(\|\bm\Delta\|_{\rm F}\le r_0\le\sqrt{P_{\rm t}}\),
\begin{align*}
    \left\|\mathbf W\mathbf W^\H-\mathbf W'\mathbf W'^\H\right\|_{\rm F}
    &\le2\|\mathbf W'\|_{\rm F}\|\bm\Delta\|_{\rm F}+\|\bm\Delta\|_{\rm F}^2\le3\sqrt{P_{\rm t}}\,r_0.
\end{align*}
Choosing
\(r_0\triangleq\min\{\sqrt{P_{\rm t}},\,\mu_0/(6c_{\rm F}\sqrt{P_{\rm t}})\}\)
gives \(\|\mathbf F(\mathbf W)-\mathbf F(\mathbf W')\|_2\le\mu_0/2\), and
Weyl's inequality together with part (a) yields
\(\mathbf F(\mathbf W)\succeq(\mu_0/2)\mathbf I\). Let
\(\mathcal U\triangleq\bigcup_{\mathbf W'\in\Sset}\{\mathbf W\mid\|\mathbf W-\mathbf W'\|_{\rm F}\le r_0\}\).
Its closure \(\bar{\mathcal U}\) is bounded, hence compact, and
\(\mathbf F\succeq(\mu_0/2)\mathbf I\) on \(\bar{\mathcal U}\) by continuity.
On the open set \(\mathcal O\triangleq\{\mathbf W\mid\mathbf F(\mathbf W)\succ\mathbf 0\}\),
\(f\) is infinitely differentiable, because \(\sigma_{{\rm c}k}^2>0\) keeps
the rate terms smooth and \(\mathbf F^{-1}\) is smooth wherever
\(\mathbf F\succ\mathbf 0\). Since \(\bar{\mathcal U}\subset\mathcal O\) is
compact, \(g_{\max}\triangleq\max_{\bar{\mathcal U}}\|\nabla f\|_{\rm F}\) and
\(L_{\rm f}\triangleq\max_{\bar{\mathcal U}}\|\nabla^2f\|_2\), where \(\nabla^2f\)
denotes the Hessian of \(f\) with respect to the real and imaginary parts
of \(\mathbf W\), are finite. Each ball
\(\{\mathbf W\mid\|\mathbf W-\mathbf W'\|_{\rm F}\le r_0\}\) is convex and
contained in \(\bar{\mathcal U}\), so Taylor's theorem with integral
remainder yields \eqref{eq:local_descent_lemma}.

\subsection{Proof of Lemma~\ref{lem:projection}}
\label{app:projection}

Let \(\mathcal E(\mathbf E,\mathbf P)\triangleq\|\mathbf E\mathbf P-\mathbf W_{\rm f}^{[t]}\|_{\rm F}^2\).
Each digital update \eqref{Update P} minimizes \(\mathcal E\) over
\(\mathbf P\) exactly, and each analog update \eqref{Update E} does not
increase \(\mathcal E\), since it maximizes a tight minorizer of
\eqref{P_analog_ref} whenever \(\varrho^{(i)}\ge\lambda_{\max}(\mathbf C_2^{(i)})\).
Hence, \(\mathcal E\) is nonincreasing along
Algorithm~\ref{alg:subproblem} for any iteration budget. Let
\(\mathbf X\triangleq\mathbf E^{(i)}\mathbf P^{(i)}\) be the iterate at
termination, before the normalization \eqref{eq:digital_normalization}, and
\(a\triangleq\langle\mathbf W^{[t]},\mathbf W_{\rm f}^{[t]}\rangle\). The first
digital update uses \(\mathbf E^{(0)}=\mathbf E^{[t]}\), whose range contains
the columns of \(c\mathbf W^{[t]}=\mathbf E^{[t]}(c\mathbf P^{[t]})\) for every
\(c\in\mathbb R\). Therefore,
\begin{align*}
    \|\mathbf X-\mathbf W_{\rm f}^{[t]}\|_{\rm F}^2
    &\le\min_{c\in\mathbb R}\|c\mathbf W^{[t]}-\mathbf W_{\rm f}^{[t]}\|_{\rm F}^2
    =\|\mathbf W_{\rm f}^{[t]}\|_{\rm F}^2-\frac{a^2}{P_{\rm t}},
\end{align*}
i.e., \(2\langle\mathbf X,\mathbf W_{\rm f}^{[t]}\rangle\ge\|\mathbf X\|_{\rm F}^2+a^2/P_{\rm t}\).
By \eqref{eq:radial_derivative},
\(a=\langle\mathbf W^{[t]},\nabla f(\mathbf W^{[t]})\rangle+\lambda^{[t]}P_{\rm t}>0\),
so \(\mathbf X\neq\mathbf 0\), and the arithmetic--geometric mean inequality
gives \(\langle\mathbf X,\mathbf W_{\rm f}^{[t]}\rangle\ge a\|\mathbf X\|_{\rm F}/\sqrt{P_{\rm t}}\).
Hence, the normalized output
\(\mathbf W_{+}=\sqrt{P_{\rm t}}\mathbf X/\|\mathbf X\|_{\rm F}\in\Wset\)
satisfies \(\langle\mathbf W_{+},\mathbf W_{\rm f}^{[t]}\rangle\ge a\),
which proves (a). For (b), since
\(\|\mathbf W_{+}\|_{\rm F}=\|\mathbf W^{[t]}\|_{\rm F}=\sqrt{P_{\rm t}}\),
we have \(\langle\mathbf W^{[t]},\bm\Delta\rangle=-\|\bm\Delta\|_{\rm F}^2/2\).
Substituting \(\mathbf W_{\rm f}^{[t]}=\nabla f(\mathbf W^{[t]})+\lambda^{[t]}\mathbf W^{[t]}\)
into (a) gives
\(\langle\nabla f(\mathbf W^{[t]}),\bm\Delta\rangle+\lambda^{[t]}\langle\mathbf W^{[t]},\bm\Delta\rangle\ge0\),
i.e.,
\(\langle\nabla f(\mathbf W^{[t]}),\bm\Delta\rangle\ge\frac{\lambda^{[t]}}{2}\|\bm\Delta\|_{\rm F}^2\).
The Cauchy--Schwarz inequality then yields
\(\|\bm\Delta\|_{\rm F}\le2\|\nabla f(\mathbf W^{[t]})\|_{\rm F}/\lambda^{[t]}\).

\bibliographystyle{IEEEbib} 
\bibliography{Reference}

\end{document}